\documentclass[aps,prl,10pt,twocolumn,superscriptaddress,amsmath,amssymb,floatfix]{revtex4-2}
\usepackage{amsthm,mathtools}
\usepackage{physics}
\usepackage{mleftright}
\mleftright
\usepackage{xcolor}
\usepackage[colorlinks=true,linkcolor=blue!50!black,citecolor=blue!50!black,urlcolor=blue!50!black]{hyperref}
\hypersetup{pdfcreator={},pdfproducer={}}
\ifdefined\pdfinfoomitdate
  \pdftrailerid{}
\fi
\theoremstyle{definition}
\newtheorem{theorem}{Theorem}
\newtheorem{corollary}[theorem]{Corollary}
\newtheorem{proposition}[theorem]{Proposition}
\newtheorem{lemma}[theorem]{Lemma}
\newcommand{\bd}{\mathrm{d}}
\newcommand{\calJ}{\mathcal{J}}
\newcommand{\calP}{\mathcal{P}}
\DeclareMathOperator{\Pf}{Pf}

\begin{document}

\title{Calculating correlation functions in integrable spin chains\texorpdfstring{\\}{ }from local closed differential forms}
\author{Kohei Fukai}
\email{kohei.fukai@riken.jp}
\affiliation{RIKEN iTHEMS, Wako, Saitama 351-0198, Japan}
\date{December 17, 2026}

\begin{abstract}
We present an algebraic framework for calculating correlation functions in integrable spin chains by introducing local closed differential forms, which extend the concept of local conservation laws.
We define an exterior derivative from commutators with commuting conserved charges and prove that expectation values of exterior products of closed forms factorize in any nondegenerate eigenstate.
In periodic chains, local conserved charges and their currents form closed one-forms, while differentiating the commuting charges with respect to a coupling constant yields a closed two-form.
Combining these forms gives Pfaffian formulas for correlation functions, generalizing determinant formulas from one-forms alone.
Applying this framework to the spin-$1/2$ XXZ chain, we derive a general formula for calculating the expectation value of a local closed form from the Bethe roots.
For the closed one-forms, it reproduces the current mean value formula, while for the two-form associated with the anisotropy it yields a new explicit mean value formula.
\end{abstract}

\maketitle

\paragraph*{Introduction.---}
Calculating correlation functions in integrable spin chains~\cite{Bethe1931,Baxter1982,KorepinBogoliubovIzergin1993} has long been a central problem in quantum many-body physics~\cite{JimboMikiMiwaNakayashiki1992,JimboMiwa1995,JimboMiwa1996,KitanineMailletTerras2000,BoosKorepinSmirnov2003,SakaiShiroishiNishiyamaTakahashi2003,BJMST2006rqKZ,BJMST2007HGS1,BJMST2009HGS2,JMS2009HGS3,AufgebauerKlumper2012}.
In the spin-$1/2$ XXZ chain, they were found to factorize into sums of products of Taylor coefficients of a few state-dependent functions~\cite{BJMST2006Algebraic,BoosShiroishiTakahashi2005,SatoShiroishiTakahashi2005,SatoShiroishiTakahashi2006,BoosGoehmannKlumperSuzuki2007,BoosDamerauGoehmann2008,BoosGoehmann2009,TrippeGoehmannKlumper2010,SatoAufgebauerBoosGoehmannKlumperTakahashiTrippe2011,Smirnov2021QuantumGroup,GoehmannKleinemuehlWeisse2021}, with analogous structures proposed for the eight-vertex model and excited states~\cite{BJMST2005EightVertex,MestyanPozsgay2014,Pozsgay2017Excited}.
In the XXZ chain, one of these functions, $\omega$, generates the mean values of local conserved charge densities and their generalized currents~\cite{BorsiPozsgayPristyak2020,FukaiKleinemuehlPozsgayVernier2024}.

The current operators are central to generalized hydrodynamics~\cite{CastroAlvaredoDoyonYoshimura2016,BertiniColluraDeNardisFagotti2016}, and their mean values can be expressed exactly in terms of Bethe roots~\cite{BorsiPozsgayPristyak2020,Pozsgay2020Currents,Pozsgay2020Algebraic,BorsiPristyakPozsgay2021,PristyakPozsgay2023}.
Moreover, their continuity equations imply that expectation values of antisymmetrized products of charge densities and currents factorize into determinants of their mean values in eigenstates~\cite{PozsgayJiangTakacs2020,Fukai2026}.
These products, called current minors, were used in Ref.~\cite{Fukai2026} to calculate short-distance correlations of generators of the Temperley--Lieb algebra~\cite{TemperleyLieb1971}, in particular in the XXZ chain.
However, how can this approach be extended to more general correlations, such as longitudinal spin correlations in the XXZ chain?
What algebraic structure underlies their factorization?

In this Letter, we present an algebraic framework for the factorization of correlation functions in general integrable models by introducing local closed differential forms, which extend the concept of local conservation laws.
For commuting conserved charges, we define an exterior derivative from their commutators and prove that the expectation value of any exterior product of closed forms factorizes in a nondegenerate simultaneous eigenstate (Theorem~\ref{thm:factor}).
The proof uses only closedness and requires neither the Yang--Baxter equation nor the Bethe ansatz.
Integrability allows us to construct closed forms locally: local conserved charges yield closed one- and two-forms.
While exterior products of the one-forms correspond to the current minors of Ref.~\cite{Fukai2026}, we explicitly construct the two-form by differentiating the charges with respect to a coupling constant.
Combining these forms gives Pfaffian formulas (Corollary~\ref{cor:pf}), yielding the expectation value of any local operator decomposed into their products (Corollary~\ref{cor:decomp}).

Applying this framework to the spin-$1/2$ XXZ chain, we derive a general formula for calculating the expectation value of a local closed form from the Bethe roots (Theorem~\ref{thm:means}).
For closed one-forms, our formula reproduces the known mean values of generalized currents (Corollary~\ref{cor:currents}).
For the two-form associated with the anisotropy, we obtain a new explicit formula (Corollary~\ref{cor:anisotropy}) and identify another such function, $\omega'$~\cite{BoosGoehmannKlumperSuzuki2007,TrippeGoehmannKlumper2010,Pozsgay2017Excited}, as the generating function of its mean values.
Combining these results with operator decompositions (Proposition~\ref{prop:xxz}), we obtain $\ev{\sigma^z_1\sigma^z_3}$, $\ev{\sigma^x_1\sigma^x_3}$, $\ev{\sigma^z_1\sigma^z_2\sigma^z_3}$, and the three-site emptiness formation probability.

\paragraph*{Closed forms.---}
We define closed operator-valued forms for a finite set of mutually commuting operators $\{Q_\mu\}$:
\begin{equation}\label{eq:comm}
 \comm{Q_\mu}{Q_\nu}=0 .
\end{equation}
We introduce formal anticommuting basis one-forms $\bd t_\mu$ ($\bd t_\mu\wedge\bd t_\nu=-\bd t_\nu\wedge\bd t_\mu$) that commute with all operators.
An operator-valued $p$-form is a sum $X=\sum_I X_I\,\bd t_I$ with operator coefficients $X_I$, where $I=(\mu_1,\ldots,\mu_p)$ runs over strictly increasing tuples and $\bd t_I=\bd t_{\mu_1}\wedge\cdots\wedge\bd t_{\mu_p}$ (a $0$-form is an operator).
The exterior product multiplies the operator coefficients in order: $(A\,\bd t_I)\wedge(B\,\bd t_J)=AB\,\bd t_I\wedge\bd t_J$.
For an operator $A$, we define
\begin{equation}\label{eq:extd}
 \bd A=\sum_\mu(\partial_\mu A)\,\bd t_\mu,\qquad \partial_\mu A\equiv\comm{Q_\mu}{A}.
\end{equation}
We extend the exterior derivative to $p$-forms by $\bd X=\sum_I\bd X_I\wedge\bd t_I$.
Then $\bd^2=0$ by Eq.~\eqref{eq:comm}, and $\bd(X\wedge Y)=(\bd X)\wedge Y+(-1)^p X\wedge\bd Y$ for a $p$-form $X$.
We call $X$ \emph{closed} if $\bd X=0$.

\paragraph*{Factorization.---}
We assume that the $Q_\mu$ are simultaneously diagonalizable, possibly in a sector preserved by all operators under consideration.
Let $\ket{E}$ and $\bra{E}$ be simultaneous right and left eigenvectors with the same eigenvalues and $\braket{E}=1$.
We write $\ev{X}\equiv\mel{E}{X}{E}$ for an operator or a form $X$.
Since the $\bd t_\mu$ commute with all operators, the matrix elements of $X=\sum_I X_I\,\bd t_I$ are the scalar-valued forms $\mel{\phi}{X}{\psi}=\sum_I\mel{\phi}{X_I}{\psi}\,\bd t_I$.
We call $\ket{E}$ \emph{nondegenerate} if the simultaneous eigenspace containing $\ket{E}$ is one-dimensional.

\begin{theorem}\label{thm:factor}
If $\ket{E}$ is nondegenerate, then for any closed forms $X_1,\ldots,X_n$,
\begin{equation}\label{eq:factor}
 \ev{X_1\wedge\cdots\wedge X_n}
 =\ev{X_1}\wedge\cdots\wedge\ev{X_n}.
\end{equation}
\end{theorem}

\begin{proof}
Let $\{\ket a\}$ be a simultaneous eigenbasis containing $\ket E$, with dual basis $\{\bra a\}$, and let $E_\mu^{(a)}$ be the eigenvalue of $Q_\mu$ on $\ket a$.
Applying Eq.~\eqref{eq:extd} to each coefficient of $X$ gives
\begin{equation}\label{eq:block}
 \mel{a}{\bd X}{b}=\lambda_{ab}\wedge\mel{a}{X}{b},
\end{equation}
where $\lambda_{ab}=\sum_\mu(E_\mu^{(a)}-E_\mu^{(b)})\bd t_\mu$.
For closed forms $X$ and $Y$,
\begin{equation}\label{eq:insert}
 \ev{X\wedge Y}=\sum_a\mel{E}{X}{a}\wedge\mel{a}{Y}{E}.
\end{equation}
Closedness and Eq.~\eqref{eq:block} yield $\lambda_{aE}\wedge\mel{E}{X}{a}=0$ (since $\lambda_{Ea}=-\lambda_{aE}$) and $\lambda_{aE}\wedge\mel{a}{Y}{E}=0$.
For $a\ne E$, nondegeneracy implies $\lambda_{aE}\ne0$.
In a basis of one-forms with $\lambda_{aE}$ first, every term of $\mel{E}{X}{a}$ and $\mel{a}{Y}{E}$ contains $\lambda_{aE}$, so $\mel{E}{X}{a}\wedge\mel{a}{Y}{E}=0$ because $\lambda_{aE}\wedge\lambda_{aE}=0$.
Only the $a=E$ term remains in Eq.~\eqref{eq:insert}, giving $\ev{X\wedge Y}=\ev{X}\wedge\ev{Y}$.
Since products of closed forms are closed, iteration gives Eq.~\eqref{eq:factor}.
\end{proof}

Since $\ev{\bd Z}=\lambda_{EE}\wedge\ev{Z}=0$ by Eq.~\eqref{eq:block}, $\ev{X}$ depends only on the cohomology class of $X$ modulo \emph{exact} forms $\bd Z$, and Theorem~\ref{thm:factor} descends to cohomology.

\paragraph*{Periodic chains.---}
Consider a periodic spin chain of $L$ sites with mutually commuting local conserved charges
\begin{equation}\label{eq:charges}
 Q_\alpha=\sum_{x=1}^{L}q_\alpha(x)\qquad(\alpha=1,\ldots,s),
\end{equation}
where the densities $q_\alpha(x)$ are local~\footnote{We call an operator local if it is independent of $L$ and its range is bounded independently of $L$.
Throughout this Letter we work at finite $L$: for any fixed finite set of charges $Q_1,\ldots,Q_s$, we take $L$ large enough that the charges commute and the supports of the local operators in each identity do not wrap around the chain.}, $Q_1=H$ is the Hamiltonian, and $Q_0=U$ is the one-site translation operator, with $A(x+1)=UA(x)U^{-1}$ and $A(L+1)=A(1)$ for any operator $A(x)$.
Here $\alpha,\beta=1,\ldots,s$ and $\mu,\nu,\rho=0,\ldots,s$.

For $Q_0=U$, the commutator $\comm{U}{A(x)}=[A(x+1)-A(x)]U$ in Eq.~\eqref{eq:extd} contains the nonlocal factor $U$.
Absorbing $-U$ into $\bd t_0$, we write $\bd A=\sum_\mu(\partial_\mu A)\,\bd t_\mu$ with
\begin{equation}\label{eq:derivative}
 \partial_0 A(x)=A(x)-A(x+1),\quad \bd t_0\,A(x)=A(x+1)\,\bd t_0.
\end{equation}
This change is merely notational: $\bd X=\sum_I\bd X_I\wedge\bd t_I$ and Theorem~\ref{thm:factor} remain valid, with $\ev{X}=\sum_I\ev{X_I}\,\bd t_I$~\footnote{In terms of the original basis, the new one-forms are $\bd\tilde t_0\equiv -U\,\bd t_0$ and $\bd\tilde t_\alpha\equiv\bd t_\alpha$ ($\alpha\ne0$).
They anticommute and satisfy $\comm{U}{A(x)}\,\bd t_0=[A(x)-A(x+1)]\,\bd\tilde t_0$ and $\bd\tilde t_0\,A(x)=A(x+1)\,\bd\tilde t_0$.
Since $\comm{Q_\mu}{U}=0$ implies $\bd U=0$, the $\bd\tilde t_\mu$ are closed, so the Leibniz rule gives $\bd X=\sum_I\bd X_I\wedge\bd\tilde t_I$ for $X=\sum_I X_I\,\bd\tilde t_I$.
Because $\bd$ and $\wedge$ are unchanged, Theorem~\ref{thm:factor} still applies to closed forms written in this basis.
On an eigenstate $\ket{E}$ with $U\ket{E}=u_E\ket{E}$, $\bd\tilde t_0\ket{E}=(-u_E\,\bd t_0)\ket{E}$, so $\mel{E}{X}{E}$ differs from $\sum_I\ev{X_I}\,\bd t_I$ only by a factor of $-u_E$ in terms containing $\bd t_0$.
Since $\bd t_0\wedge\bd t_0=0$, this factor appears once in each such term on both sides of Eq.~\eqref{eq:factor} and cancels; hence Theorem~\ref{thm:factor} remains valid for $\ev{X}=\sum_I\ev{X_I}\,\bd t_I$, and we omit the tilde.}.

Theorem~\ref{thm:factor} itself does not require locality.
In integrable chains, closed forms can be constructed locally, so that the theorem factorizes expectation values of local operators.
How do local conserved charges yield such forms?

\paragraph*{One-forms and current minors.---}
We first reformulate the current minors of Ref.~\cite{Fukai2026} in terms of closed one-forms.
For any local conserved charge $Q_r=\sum_x q_r(x)$ commuting with all the $Q_\alpha$, its generalized currents $J_{r\alpha}(x)$ satisfy the continuity equations
\begin{equation}\label{eq:current}
 J_{r\alpha}(x)-J_{r\alpha}(x+1)=\partial_\alpha q_r(x).
\end{equation}
Since the right-hand side sums to $\comm{Q_\alpha}{Q_r}=0$ over $x$, a local solution exists and is unique up to an additive scalar~\cite{FukaiKleinemuehlPozsgayVernier2024,Fukai2026}.

The charge density and its generalized currents form a closed one-form
\begin{equation}\label{eq:forms}
 \calJ_r=\sum_{\mu=0}^s\calJ_{r\mu}\,\bd t_\mu ,
\end{equation}
where $\calJ_{r0}=q_r$ and $\calJ_{r\alpha}=J_{r\alpha}$.
Its closedness, $\bd\calJ_r=0$, reads in components as the compatibility condition
\begin{equation}\label{eq:omega-closed}
 \partial_\mu\calJ_{r\nu}=\partial_\nu\calJ_{r\mu}
\end{equation}
of Ref.~\cite[Eq.~(5)]{Fukai2026}.
For $\mu=0$, Eq.~\eqref{eq:omega-closed} is Eq.~\eqref{eq:current}; the remaining components $\comm{Q_\alpha}{J_{r\beta}}=\comm{Q_\beta}{J_{r\alpha}}$ follow from Eqs.~\eqref{eq:current} and~\eqref{eq:comm}, as we prove in Eq.~\eqref{eq:d0dX} below together with $\bd K=0$.
Conversely, summing the $\mu=0$ components of $\bd X=0$ over $x$ shows that any local closed one-form consists of a local conserved charge density and its generalized currents.

The coefficients of $\calJ_{r_1}(x)\wedge\cdots\wedge\calJ_{r_n}(x)$ are the current minors~\footnote{In Ref.~\cite[Eqs.~(4) and~(6)]{Fukai2026}, the rows for the charges $Q_1,Q_2,\ldots$ are indexed from $0$ by $\calJ_{r0}=q_{r+1}$ and $\calJ_{rc}=J_{r+1,c}$; here row $r$ carries $q_r$ and $J_{r\alpha}$, with the same column labels.}: when the $\bd t_\mu$ are moved to the right, $\bd t_0$ shifts every operator to its right from $x$ to $x+1$.
For example, since $q_1(x)\,\bd t_0\wedge J_{21}(x)\,\bd t_1=q_1(x)J_{21}(x+1)\,\bd t_0\wedge\bd t_1$, the coefficient of $\bd t_0\wedge\bd t_1$ in $\calJ_1(x)\wedge\calJ_2(x)$ is $q_1(x)J_{21}(x+1)-J_{11}(x)q_2(x)$.

\paragraph*{Two-forms.---}
To go beyond current minors, we construct a local closed two-form by differentiating the commuting charges with respect to a coupling constant $g$, such as the anisotropy $\Delta$ of the XXZ chain.
Suppose that the densities $q_\alpha(x;g)$ depend smoothly on $g$ and that the charges $Q_\alpha(g)=\sum_x q_\alpha(x;g)$ satisfy $\comm{Q_\alpha(g)}{Q_\beta(g)}=0$ for every $g$.
Differentiating this commutation relation with respect to $g$ gives
\begin{equation}\label{eq:linear}
 \comm{Q_\alpha(g)}{\partial_g Q_\beta(g)}-\comm{Q_\beta(g)}{\partial_g Q_\alpha(g)}=0.
\end{equation}
The two commutators need not vanish separately.
We define the local operators $K_{\alpha\beta}(x)$ by
\begin{equation}\label{eq:K}
 \begin{aligned}
  &K_{\alpha\beta}(x)-K_{\alpha\beta}(x+1) \\
  &\qquad=\comm{Q_\alpha}{\partial_g q_\beta(x)}-\comm{Q_\beta}{\partial_g q_\alpha(x)} .
 \end{aligned}
\end{equation}
By Eq.~\eqref{eq:linear}, the right-hand side sums to zero over $x$, so Eq.~\eqref{eq:K} again has a local solution unique up to an additive scalar.
We choose $K_{\alpha\beta}=-K_{\beta\alpha}$ and set $K_{00}=0$, $K_{0\alpha}=-K_{\alpha0}=\partial_g q_\alpha$.

We thus obtain the two-form
\begin{equation}\label{eq:K-form}
 K=\sum_{\mu<\nu}K_{\mu\nu}\,\bd t_\mu\wedge\bd t_\nu .
\end{equation}
This two-form is closed, $\bd K=0$; in components,
\begin{equation}\label{eq:K-closed}
 \partial_\mu K_{\nu\rho}+\partial_\nu K_{\rho\mu}+\partial_\rho K_{\mu\nu}=0 .
\end{equation}
For $\mu=0$, Eq.~\eqref{eq:K-closed} is Eq.~\eqref{eq:K}~\footnote{More generally, replacing $\partial_g q_\alpha$ by local densities $\delta q_\alpha$ yields a local closed two-form whenever $\delta Q_\alpha=\sum_x\delta q_\alpha(x)$ satisfy $\comm{Q_\alpha}{\delta Q_\beta}-\comm{Q_\beta}{\delta Q_\alpha}=0$ (so that $Q_\alpha+\varepsilon\,\delta Q_\alpha$ commute to first order in $\varepsilon$).
Conversely, summing Eq.~\eqref{eq:K-closed} for $\mu=0$ over $x$ shows that, for any local closed two-form $K$, the operators $\delta Q_\alpha=\sum_x K_{0\alpha}(x)$ satisfy this condition.
In particular, $\delta Q_\alpha=\comm{G}{Q_\alpha}$ satisfies this condition by the Jacobi identity~\cite{BargheerBeisertLoebbert2009} whenever $\comm{G}{Q_\alpha}$ is a sum of local densities; three standard choices of $G$ are: (i) a local sum $G=\sum_x a(x)$, for which $K$ is exact (e.g., $\bd(a\,\bd t_0)$) up to a scalar two-form; (ii) the boost generator $G=\sum_x x\,q_r(x)$, giving $K=\calJ_r\wedge\bd t_0$; and (iii) the bilocal generator $G=\sum_{x<y}q_r(x)q_{r'}(y)$, giving $K=-\calJ_r\wedge\calJ_{r'}$ (with (ii) and (iii) holding up to exact and scalar two-forms on the infinite chain, taking traceless currents and the bulk terms of $\comm{G}{Q_\alpha}$).
Likewise, a linear change of basis $\delta Q_\alpha=\sum_r c_{\alpha r}Q_r$ gives $K=\sum_{\alpha,r}c_{\alpha r}\,\calJ_r\wedge\bd t_\alpha$ up to exact and scalar two-forms; hence none of these standard deformations yields a closed two-form beyond products of $\calJ_r$ and $\bd t_\mu$.}.

Both $\bd\calJ_r=0$ and $\bd K=0$ follow from $\bd^2=0$, extending the argument of Ref.~\cite{Fukai2026}.
More generally, let $X$ be a local $p$-form for which every component of $\bd X$ containing $\bd t_0$ vanishes, as holds for $X=\calJ_r$ and $X=K$ by Eqs.~\eqref{eq:current} and~\eqref{eq:K}.
For $0\notin I$, only $\partial_0$ can then contribute to the $\bd t_0\wedge\bd t_I$ component of $\bd^2X$, so $\bd^2=0$ gives
\begin{equation}\label{eq:d0dX}
 0=(\bd^2X)_{0I}=\partial_0(\bd X)_I .
\end{equation}
Thus $(\bd X)_I$ is translation invariant, and being local it must be a scalar.
It is also a sum of commutators with the $Q_\alpha$ and hence traceless, so $(\bd X)_I=0$, proving Eqs.~\eqref{eq:omega-closed} and~\eqref{eq:K-closed}.

\paragraph*{Pfaffian formula.---}
We combine $\calJ_r$ and $K$ into a closed two-form $\Omega$ to obtain a single formula for their exterior products.
Let $\bd s_r$ be auxiliary basis one-forms that commute with all operators and satisfy $\bd(\bd s_r)=0$~\footnote{The auxiliary one-forms $\bd s_r$ correspond to adding zero operators to the set $\{Q_\mu\}$, leaving $\bd$ unchanged on operators and Theorem~\ref{thm:factor} valid.}.
We then have
\begin{equation}\label{eq:closed}
 \Omega=\sum_r\bd s_r\wedge\calJ_r+K,\qquad \bd\Omega=0 .
\end{equation}

For a nondegenerate eigenstate $\ket{E}$, Theorem~\ref{thm:factor} implies that the expectation values of all powers of $\Omega$ are determined by $\ev{\calJ_{r\mu}}$ and $\ev{K_{\mu\nu}}$.
We expand $\Omega^{\wedge n}/n!$ with operator coefficients on the left as
\begin{equation}\label{eq:omega-expand}
 \frac{\Omega^{\wedge n}}{n!}=\sum_{R,C}\calP_{R;C}\,\bd s_R\wedge\bd t_C,
\end{equation}
where $R=(r_1,\ldots,r_m)$ and $C=(c_1,\ldots,c_{2n-m})$ ($0\le m\le n$) run over strictly increasing tuples, $\bd s_R=\bd s_{r_1}\wedge\cdots\wedge\bd s_{r_m}$, and $\bd t_C=\bd t_{c_1}\wedge\cdots\wedge\bd t_{c_{2n-m}}$.

\begin{corollary}\label{cor:pf}
The powers of $\Omega$ satisfy $\ev{\Omega^{\wedge n}}=\ev{\Omega}^{\wedge n}$, and
\begin{equation}\label{eq:pf}
 \ev{\calP_{R;C}}=\Pf\begin{pmatrix}0&\ev{\calJ}_{R;C}\\-\ev{\calJ}_{R;C}^{\mathsf T}&\ev{K}_C\end{pmatrix},
\end{equation}
where $\ev{\calJ}_{R;C}$ and $\ev{K}_C$ are the matrices with entries $\ev{\calJ_{r\mu}}$ ($r\in R$, $\mu\in C$) and $\ev{K_{\mu\nu}}$ ($\mu,\nu\in C$).
\end{corollary}

The case $m=n$ gives the determinant formula for current minors~\cite[Theorem~2]{Fukai2026}.

The simplest product involving $K$ is $\calJ_r(x)\wedge K(x)$, whose $\bd t_0\wedge\bd t_1\wedge\bd t_2$ coefficient is
\begin{equation}\label{eq:mixed}
 \calJ_{r0}(x)K_{12}(x+1)-\calJ_{r1}(x)K_{02}(x)+\calJ_{r2}(x)K_{01}(x) .
\end{equation}
Its expectation value coincides with $\ev{\calP_{r;012}}=\ev{\calJ_{r0}}\ev{K_{12}}-\ev{\calJ_{r1}}\ev{K_{02}}+\ev{\calJ_{r2}}\ev{K_{01}}$.

To calculate expectation values of general local operators, we define~\cite{Fukai2026}
\begin{equation}\label{eq:dA}
 \partial\mathcal A=\Bigl\{\sum_{\mu=0}^s\partial_\mu A_\mu\Bigm|A_\mu\in\mathcal A\Bigr\},
\end{equation}
where $\mathcal A$ is the space of local operators; thus $\partial\mathcal A$ consists of sums of lattice differences $A(x)-A(x+1)$ and commutators $\comm{Q_\alpha}{A}$ for $A\in\mathcal A$.
If $O\in\partial\mathcal A$, then $\ev{O}=0$ because $\ev{\partial_\mu A}=0$.
We write $A\equiv B\pmod{\partial\mathcal A}$ if $A-B\in\partial\mathcal A$, which implies $\ev{A}=\ev{B}$.

\begin{corollary}\label{cor:decomp}
If $O\in\mathcal A$ satisfies
\begin{equation}\label{eq:decomp}
 O\equiv\sum_I c_I\,\calP_{R_I;C_I}\pmod{\partial\mathcal A}
\end{equation}
with scalar coefficients $c_I$, then
\begin{equation}\label{eq:decomp-ev}
 \ev{O}=\sum_I c_I\,\Pf\begin{pmatrix}0&\ev{\calJ}_{R_I;C_I}\\-\ev{\calJ}_{R_I;C_I}^{\mathsf T}&\ev{K}_{C_I}\end{pmatrix}.
\end{equation}
\end{corollary}

\paragraph*{XXZ chain.---}
We now consider the periodic spin-$1/2$ XXZ chain, whose Hamiltonian is
\begin{equation}\label{eq:xxz-H}
 H=\sum_{j=1}^{L}\bigl[\sigma^x_j\sigma^x_{j+1}+\sigma^y_j\sigma^y_{j+1}+\Delta(\sigma^z_j\sigma^z_{j+1}-1)\bigr],
\end{equation}
where $\sigma^{x,y,z}_j$ are the Pauli matrices at site $j$ and $\Delta$ is the anisotropy.
Taking $q_1(j)$ to be the summand of Eq.~\eqref{eq:xxz-H}, we use the first two local conserved charges~\cite{Tetelman1982,GrabowskiMathieu1995,NienhuisHuijgen2021} with $q_2(j)=\comm{q_1(j)}{q_1(j+1)}$, together with the magnetization density $q_z(j)=\sigma^z_j$~\footnote{We include the magnetization $Q_z=\sum_{j=1}^L\sigma^z_j$ among the commuting charges defining $\partial\mathcal A$.}.
Differentiating with respect to $g=\Delta$ yields the closed two-form $K$ with $K_{01}(j)=\sigma^z_j\sigma^z_{j+1}-1$.
We normalize the currents $J_{r\alpha}$~\cite[Eq.~(2.6)]{BorsiPozsgayPristyak2020} and $K_{\alpha\beta}$ to have zero expectation value in the fully polarized state $\ket{0}=\ket{\uparrow\cdots\uparrow}$.
Since translates agree modulo $\partial\mathcal A$, we omit the site index on the right-hand sides below (for the proof and the explicit expression for $K_{12}$, see Sec.~\ref{sm:xxz-decomp}~\cite{SM}).

\begin{proposition}\label{prop:xxz}
Modulo $\partial\mathcal A$,
\begin{align}
 &16\Delta(\sigma^z_1\sigma^z_3-1)\equiv -\Delta K_{12}+2J_{21}-J_{12}\notag\\
 &\qquad+16\Delta K_{01}+16q_1,\label{eq:xxz-z1z3}\\
 &32\Delta\sigma^x_1\sigma^x_3\equiv \Delta K_{12}+2J_{21}-J_{12}\notag\\
 &\qquad+16\Delta(1-2\Delta^2)K_{01}+16(2\Delta^2+1)q_1,\label{eq:xxz-t13}\\
 &16(\Delta^2-1)(\sigma^z_1\sigma^z_2\sigma^z_3-\sigma^z_1)\equiv 2J_{z2}\notag\\
 &\qquad+(\Delta^2+2)\calP_{z;012}-\Delta\,\calP_{z1;02}+2\Delta\,\calP_{z2;01},\label{eq:xxz-zzz}
\end{align}
where the row indices in $\calP_{R;C}$ are ordered as $z,1,2$.
\end{proposition}

For a simultaneous eigenstate with fixed magnetization, Eqs.~\eqref{eq:xxz-z1z3} and~\eqref{eq:xxz-t13} give
\begin{align}
 \ev{\sigma^z_1\sigma^z_3}&=1+\frac{-\Delta \ev{K_{12}}+2\ev{\calJ_{21}}-\ev{\calJ_{12}}}{16\Delta}\notag\\
 &\quad+\ev{K_{01}}+\frac{\ev{\calJ_{10}}}{\Delta},\label{eq:ev-z1z3}\\
 \ev{\sigma^x_1\sigma^x_3}&=\frac{\Delta \ev{K_{12}}+2\ev{\calJ_{21}}-\ev{\calJ_{12}}}{32\Delta}\notag\\
 &\quad+\frac{1-2\Delta^2}{2}\ev{K_{01}}+\frac{2\Delta^2+1}{2\Delta}\ev{\calJ_{10}}.\label{eq:ev-x1x3}
\end{align}
If the state is nondegenerate within its magnetization sector, Corollary~\ref{cor:decomp} applied to Eq.~\eqref{eq:xxz-zzz} gives
\begin{align}
 &16(\Delta^2-1)\bigl(\ev{\sigma^z_1\sigma^z_2\sigma^z_3}-\ev{\calJ_{z0}}\bigr)=2\ev{\calJ_{z2}}\notag\\
 &\quad+(\Delta^2+2)\bigl(\ev{\calJ_{z0}}\ev{K_{12}}-\ev{\calJ_{z1}}\ev{K_{02}}+\ev{\calJ_{z2}}\ev{K_{01}}\bigr)\notag\\
 &\quad+\Delta\bigl(\ev{\calJ_{z0}}\ev{\calJ_{12}}-\ev{\calJ_{z2}}\ev{\calJ_{10}}\bigr)\notag\\
 &\quad-2\Delta\bigl(\ev{\calJ_{z0}}\ev{\calJ_{21}}-\ev{\calJ_{z1}}\ev{\calJ_{20}}\bigr).\label{eq:ev-zzz}
\end{align}

The three-site emptiness formation probability~\cite{KorepinIzerginEsslerUglov1994,KitanineMailletTerras2000,BoosKorepin2001,BoosKorepinSmirnov2003,BoosGoehmannKlumperSuzuki2007} $P(3)=\ev*{\prod_{j=1}^3\frac{1+\sigma^z_j}{2}}$ follows from Eqs.~\eqref{eq:ev-z1z3} and~\eqref{eq:ev-zzz}, since
$
 8P(3)=3+3\ev{\calJ_{z0}}+2\ev{K_{01}}+\ev{\sigma^z_1\sigma^z_3}
 +\ev{\sigma^z_1\sigma^z_2\sigma^z_3}
$.

\paragraph*{Mean values of local closed forms.---}
To express the expectation values of local closed forms in terms of Bethe roots, consider a regular $M$-magnon Bethe eigenstate~\footnote{We take $\Delta$ generic and the roots $\lambda_j$ distinct modulo $\pi$, with $\mathrm e^{\mathrm i p(\lambda_j)}$ and $\mathcal S(\lambda_j-\lambda_k)$ finite and nonzero and $\det G\ne0$.} of the XXZ chain with roots $\lambda_1,\ldots,\lambda_M$.
For $\Delta=\cosh\eta$, the one-particle momentum $p(\lambda)$ and scattering amplitude $\mathcal S(\lambda)$ are given by $\mathrm e^{\mathrm i p(\lambda)}=\sin(\lambda-\mathrm i\eta/2)/\sin(\lambda+\mathrm i\eta/2)$ and $\mathcal S(\lambda)=\sin(\lambda+\mathrm i\eta)/\sin(\lambda-\mathrm i\eta)$.
We normalize the charges $Q_\alpha$ by $Q_\alpha\ket{0}=0$, write their eigenvalues as $\sum_j\epsilon_\alpha(\lambda_j)$, and set $\epsilon_0(\lambda)=\mathrm i p(\lambda)$.
The Bethe equations are $2\pi\mathrm i I_j=L\epsilon_0(\lambda_j)+\sum_{k\ne j}\log\mathcal S(\lambda_j-\lambda_k)$ with $I_j\in\mathbb Z$, and the Gaudin matrix is $G_{jk}=2\pi\mathrm i\,\partial_{\lambda_k}I_j$ (Sec.~\ref{sm:bethe}~\cite{SM}).
We define
\begin{equation}\label{eq:GVw}
 v_{\mu j}=\sum_{k=1}^M(G^{-1})_{jk}\epsilon'_\mu(\lambda_k),\qquad
 V_j=\sum_{\mu=0}^s v_{\mu j}\,\bd t_\mu ,
\end{equation}
where $\epsilon'_\mu=\partial_\lambda\epsilon_\mu$.
The row sums of $G$ give $v_{0j}=1/L$.

\begin{theorem}\label{thm:means}
Let $X$ be a local closed $p$-form.
If at least $p+1$ of the $\epsilon'_\mu$ are linearly independent, there exist kernels $C_n^X$ independent of $L$ and $M$ such that in every regular $M$-magnon Bethe eigenstate,
\begin{equation}\label{eq:pform-means}
 \ev{X}=\sum_{n=0}^{p}\sum_{1\le j_1<\cdots<j_n\le M}
 \biggl(\bigwedge_{a=1}^n V_{j_a}\biggr)\wedge C_n^X(\lambda_{j_1},\!\ldots,\!\lambda_{j_n}).
\end{equation}
Here $C_0^X=\mel{0}{X}{0}$.
The $C_n^X$ are scalar-valued $(p-n)$-forms, antisymmetric in their arguments and rational in $\mathrm e^{\mathrm i\lambda_j}$.
\end{theorem}

Theorem~\ref{thm:means} is proved in Sec.~\ref{sm:bethe}~\cite{SM} by induction on $M$: locality and closedness determine the kernels $C_n^X$ for $n\le p$ and force the sum to terminate at $n=p$, since a $p$-form cannot contain more than $p$ linearly independent one-forms as factors.

In Eq.~\eqref{eq:pform-means}, $\ev{\calJ_{r0}}$ and $\ev{\calJ_{r\alpha}}$ share a single kernel $C_1^{\calJ_r}$.
For one magnon, $\ev{\calJ_{r0}}=C_1^{\calJ_r}/L=\epsilon_r/L$, so $C_1^{\calJ_r}=\epsilon_r$.

\begin{corollary}\label{cor:currents}
The mean values of $\calJ_r$ satisfy
\begin{equation}\label{eq:jroots}
 \ev{\calJ_{r\mu}}=\boldsymbol v_\mu^{\mathsf T}\boldsymbol\epsilon_r ,
\end{equation}
where $\boldsymbol v_\mu$ and $\boldsymbol\epsilon_r$ are the column vectors with entries $v_{\mu j}$ and $\epsilon_r(\lambda_j)$.
\end{corollary}

For $\mu\ge1$, this recovers the current mean value formula~\cite{BorsiPozsgayPristyak2020}.
For $r=z$, we set $\epsilon_z(\lambda)=-2$ in Eq.~\eqref{eq:jroots} for $\mu\ge1$, while $\ev{\calJ_{z0}}=1-2M/L$~\footnote{The magnetization $Q_z=\sum_{j=1}^L\sigma^z_j$ has $M$-magnon eigenvalue $L-2M=L+\sum_{j=1}^M\epsilon_z(\lambda_j)$, so in Eq.~\eqref{eq:pform-means} $\calJ_z$ has $C_0^{\calJ_z}=\bd t_0$ and $C_1^{\calJ_z}=\epsilon_z=-2$.}.

By Theorem~\ref{thm:means}, the components $\ev{K_{0\alpha}}$ for one and two magnons determine $\ev{K_{\alpha\beta}}$ for arbitrary $M$.
Evaluating $\ev{K_{0\alpha}}$ via the Feynman--Hellmann theorem and the Bethe equations, we can choose (Sec.~\ref{sm:corollaries}~\cite{SM})
\begin{equation*}
 (C_1^K(\lambda))_\mu=\partial_\Delta\epsilon_\mu(\lambda),\quad
 C_2^K(\lambda,\lambda')=\partial_\Delta\log\mathcal S(\lambda-\lambda').
\end{equation*}

\begin{corollary}\label{cor:anisotropy}
The mean values of $K$ satisfy
\begin{equation}\label{eq:kroots}
 \ev{K_{\mu\nu}}=\boldsymbol v_\mu^{\mathsf T}\partial_\Delta\boldsymbol\epsilon_\nu-\boldsymbol v_\nu^{\mathsf T}\partial_\Delta\boldsymbol\epsilon_\mu+\boldsymbol v_\mu^{\mathsf T}B\boldsymbol v_\nu ,
\end{equation}
where $\partial_\Delta\boldsymbol\epsilon_\mu$ is the column vector with entries $\partial\epsilon_\mu(\lambda)/\partial\Delta|_{\lambda=\lambda_j}$, $B_{jk}=\partial\log\mathcal S(\lambda)/\partial\Delta|_{\lambda=\lambda_j-\lambda_k}$ for $j\ne k$, and $B_{jj}=0$.
\end{corollary}

Because of the term $\boldsymbol v_\mu^{\mathsf T}B\boldsymbol v_\nu$ in Eq.~\eqref{eq:kroots}, $K$ is a nontrivial two-form that cannot be formed from exterior products of closed one-forms modulo exact forms.

The two functions $\omega$ and $\omega'$ appearing in the factorized correlation functions~\cite{BoosGoehmannKlumperSuzuki2007,TrippeGoehmannKlumper2010} generate the mean values of $\calJ_\alpha$ and $K$, respectively, up to normalization and state-independent shifts (Sec.~\ref{sm:pozsgay}~\cite{SM}).
Combining Eqs.~\eqref{eq:ev-z1z3} and~\eqref{eq:ev-x1x3} with Corollaries~\ref{cor:currents} and~\ref{cor:anisotropy} proves the conjectured finite-volume excited-state formulas for $\ev{\sigma^z_1\sigma^z_3}$ and $\ev{\sigma^x_1\sigma^x_3}$~\cite{Pozsgay2017Excited}.
Equation~\eqref{eq:ev-zzz} also gives $\ev{\sigma^z_1\sigma^z_2\sigma^z_3}$ and $P(3)$, which are not covered by Ref.~\cite{Pozsgay2017Excited} because $\sigma^z_1\sigma^z_2\sigma^z_3$ is odd under spin reflection.
Similarly, any local operator decomposed as in Eq.~\eqref{eq:decomp} using higher local conserved charges admits a factorized formula in terms of the Bethe roots.

\paragraph*{Outlook.---}
An important question is whether there exist nontrivial local closed forms independent of $\calJ_r$ and $K$ (not generated by their exterior products modulo exact forms) and how to construct them.
A related question is whether $\calJ_r$ and $K$ suffice to calculate all local correlation functions of an integrable model via Corollary~\ref{cor:decomp}; for the generic XXZ chain, we expect that they do.
We also expect a direct relation between this framework and the hidden Grassmann structure~\cite{BJMST2007HGS1,BJMST2009HGS2,JMS2009HGS3}, which remains to be clarified.

The concept of closed forms and Theorem~\ref{thm:factor} apply directly to integrable spin chains with open boundary conditions or inhomogeneities, where the factorization of correlation functions without translational invariance is an interesting problem.
We expect Theorem~\ref{thm:means} to extend to other integrable models.
Since explicit local conserved charge densities are known for various lattice models~\cite{Anshelevich1980,GrabowskiMathieu1994,GrabowskiMathieu1995,NozawaFukai2020,Nozawa2022Thesis,YamadaFukai2023,FukaiYamada2026,Fukai2023Hubbard,Fukai2024Thesis,Fukai2024HubbardCompleteness,FukaiPozsgayVona2026II,SanataniShiraishi2026,IwasakiKatsura2026}, it would be worthwhile to investigate closed forms and the factorization of correlation functions in these models.

\paragraph*{Acknowledgments.---}
The author thanks Bal\'azs Pozsgay for helpful comments on the manuscript.
The author was supported by JSPS KAKENHI Grant-in-Aid for Early-Career Scientists (Grant No.~JP26K17045), JSPS KAKENHI Grant-in-Aid for JSPS Fellows (Grant No.~JP26KJ0404), and the JSPS Bilateral Program with MTA (Project No.~120263802).

\paragraph*{Data availability.---}
No data were created or analyzed in this study.

\paragraph*{AI Use Disclosure.---}
The author used models from Anthropic (Claude Fable~5.2 and Claude Opus~5.5), \mbox{OpenAI} (GPT-6.3~Astra), and Google (Gemini~4~Neon) for assistance with the proof of Theorem~\ref{thm:means} and the revision of the manuscript.
The author checked all derivations and proofs and takes full responsibility for the content.

\bibliography{letter-references}

\begin{thebibliography}{67}%
\makeatletter
\providecommand \@ifxundefined [1]{%
 \@ifx{#1\undefined}
}%
\providecommand \@ifnum [1]{%
 \ifnum #1\expandafter \@firstoftwo
 \else \expandafter \@secondoftwo
 \fi
}%
\providecommand \@ifx [1]{%
 \ifx #1\expandafter \@firstoftwo
 \else \expandafter \@secondoftwo
 \fi
}%
\providecommand \natexlab [1]{#1}%
\providecommand \enquote  [1]{``#1''}%
\providecommand \bibnamefont  [1]{#1}%
\providecommand \bibfnamefont [1]{#1}%
\providecommand \citenamefont [1]{#1}%
\providecommand \href@noop [0]{\@secondoftwo}%
\providecommand \href [0]{\begingroup \@sanitize@url \@href}%
\providecommand \@href[1]{\@@startlink{#1}\@@href}%
\providecommand \@@href[1]{\endgroup#1\@@endlink}%
\providecommand \@sanitize@url [0]{\catcode `\\12\catcode `\$12\catcode
  `\&12\catcode `\#12\catcode `\^12\catcode `\_12\catcode `\%12\relax}%
\providecommand \@@startlink[1]{}%
\providecommand \@@endlink[0]{}%
\providecommand \url  [0]{\begingroup\@sanitize@url \@url }%
\providecommand \@url [1]{\endgroup\@href {#1}{\urlprefix }}%
\providecommand \urlprefix  [0]{URL }%
\providecommand \Eprint [0]{\href }%
\providecommand \doibase [0]{https://doi.org/}%
\providecommand \selectlanguage [0]{\@gobble}%
\providecommand \bibinfo  [0]{\@secondoftwo}%
\providecommand \bibfield  [0]{\@secondoftwo}%
\providecommand \translation [1]{[#1]}%
\providecommand \BibitemOpen [0]{}%
\providecommand \bibitemStop [0]{}%
\providecommand \bibitemNoStop [0]{.\EOS\space}%
\providecommand \EOS [0]{\spacefactor3000\relax}%
\providecommand \BibitemShut  [1]{\csname bibitem#1\endcsname}%
\let\auto@bib@innerbib\@empty
%</preamble>
\bibitem [{\citenamefont {Bethe}(1931)}]{Bethe1931}%
  \BibitemOpen
  \bibfield  {author} {\bibinfo {author} {\bibfnamefont {H.}~\bibnamefont
  {Bethe}},\ }\bibfield  {title} {\bibinfo {title} {Zur {Theorie} der
  {Metalle}},\ }\href {https://doi.org/10.1007/BF01341708} {\bibfield
  {journal} {\bibinfo  {journal} {Z. Phys.}\ }\textbf {\bibinfo {volume}
  {71}},\ \bibinfo {pages} {205} (\bibinfo {year} {1931})}\BibitemShut
  {NoStop}%
\bibitem [{\citenamefont {Baxter}(1982)}]{Baxter1982}%
  \BibitemOpen
  \bibfield  {author} {\bibinfo {author} {\bibfnamefont {R.~J.}\ \bibnamefont
  {Baxter}},\ }\href@noop {} {\emph {\bibinfo {title} {Exactly Solved Models in
  Statistical Mechanics}}}\ (\bibinfo  {publisher} {Academic Press},\ \bibinfo
  {address} {London},\ \bibinfo {year} {1982})\BibitemShut {NoStop}%
\bibitem [{\citenamefont {Korepin}\ \emph {et~al.}(1993)\citenamefont
  {Korepin}, \citenamefont {Bogoliubov},\ and\ \citenamefont
  {Izergin}}]{KorepinBogoliubovIzergin1993}%
  \BibitemOpen
  \bibfield  {author} {\bibinfo {author} {\bibfnamefont {V.~E.}\ \bibnamefont
  {Korepin}}, \bibinfo {author} {\bibfnamefont {N.~M.}\ \bibnamefont
  {Bogoliubov}},\ and\ \bibinfo {author} {\bibfnamefont {A.~G.}\ \bibnamefont
  {Izergin}},\ }\href {https://doi.org/10.1017/CBO9780511628832} {\emph
  {\bibinfo {title} {Quantum Inverse Scattering Method and Correlation
  Functions}}},\ Cambridge Monographs on Mathematical Physics\ (\bibinfo
  {publisher} {Cambridge University Press},\ \bibinfo {address} {Cambridge},\
  \bibinfo {year} {1993})\BibitemShut {NoStop}%
\bibitem [{\citenamefont {Jimbo}\ \emph {et~al.}(1992)\citenamefont {Jimbo},
  \citenamefont {Miki}, \citenamefont {Miwa},\ and\ \citenamefont
  {Nakayashiki}}]{JimboMikiMiwaNakayashiki1992}%
  \BibitemOpen
  \bibfield  {author} {\bibinfo {author} {\bibfnamefont {M.}~\bibnamefont
  {Jimbo}}, \bibinfo {author} {\bibfnamefont {K.}~\bibnamefont {Miki}},
  \bibinfo {author} {\bibfnamefont {T.}~\bibnamefont {Miwa}},\ and\ \bibinfo
  {author} {\bibfnamefont {A.}~\bibnamefont {Nakayashiki}},\ }\bibfield
  {title} {\bibinfo {title} {Correlation functions of the {XXZ} model for
  {$\Delta<-1$}},\ }\href {https://doi.org/10.1016/0375-9601(92)91128-E}
  {\bibfield  {journal} {\bibinfo  {journal} {Phys. Lett. A}\ }\textbf
  {\bibinfo {volume} {168}},\ \bibinfo {pages} {256} (\bibinfo {year}
  {1992})},\ \Eprint {https://arxiv.org/abs/hep-th/9205055} {hep-th/9205055}
  \BibitemShut {NoStop}%
\bibitem [{\citenamefont {Jimbo}\ and\ \citenamefont
  {Miwa}(1995)}]{JimboMiwa1995}%
  \BibitemOpen
  \bibfield  {author} {\bibinfo {author} {\bibfnamefont {M.}~\bibnamefont
  {Jimbo}}\ and\ \bibinfo {author} {\bibfnamefont {T.}~\bibnamefont {Miwa}},\
  }\href {https://doi.org/10.1090/cbms/085} {\emph {\bibinfo {title} {Algebraic
  Analysis of Solvable Lattice Models}}},\ \bibinfo {series} {CBMS Regional
  Conference Series in Mathematics}, Vol.~\bibinfo {volume} {85}\ (\bibinfo
  {publisher} {American Mathematical Society},\ \bibinfo {address} {Providence,
  RI},\ \bibinfo {year} {1995})\BibitemShut {NoStop}%
\bibitem [{\citenamefont {Jimbo}\ and\ \citenamefont
  {Miwa}(1996)}]{JimboMiwa1996}%
  \BibitemOpen
  \bibfield  {author} {\bibinfo {author} {\bibfnamefont {M.}~\bibnamefont
  {Jimbo}}\ and\ \bibinfo {author} {\bibfnamefont {T.}~\bibnamefont {Miwa}},\
  }\bibfield  {title} {\bibinfo {title} {Quantum {KZ} equation with {$|q|=1$}
  and correlation functions of the {XXZ} model in the gapless regime},\ }\href
  {https://doi.org/10.1088/0305-4470/29/12/005} {\bibfield  {journal} {\bibinfo
   {journal} {J. Phys. A}\ }\textbf {\bibinfo {volume} {29}},\ \bibinfo {pages}
  {2923} (\bibinfo {year} {1996})},\ \Eprint
  {https://arxiv.org/abs/hep-th/9601135} {hep-th/9601135} \BibitemShut
  {NoStop}%
\bibitem [{\citenamefont {Kitanine}\ \emph {et~al.}(2000)\citenamefont
  {Kitanine}, \citenamefont {Maillet},\ and\ \citenamefont
  {Terras}}]{KitanineMailletTerras2000}%
  \BibitemOpen
  \bibfield  {author} {\bibinfo {author} {\bibfnamefont {N.}~\bibnamefont
  {Kitanine}}, \bibinfo {author} {\bibfnamefont {J.~M.}\ \bibnamefont
  {Maillet}},\ and\ \bibinfo {author} {\bibfnamefont {V.}~\bibnamefont
  {Terras}},\ }\bibfield  {title} {\bibinfo {title} {Correlation functions of
  the {XXZ} {Heisenberg} spin-$\frac12$ chain in a magnetic field},\ }\href
  {https://doi.org/10.1016/S0550-3213(99)00619-7} {\bibfield  {journal}
  {\bibinfo  {journal} {Nucl. Phys. B}\ }\textbf {\bibinfo {volume} {567}},\
  \bibinfo {pages} {554} (\bibinfo {year} {2000})},\ \Eprint
  {https://arxiv.org/abs/math-ph/9907019} {math-ph/9907019} \BibitemShut
  {NoStop}%
\bibitem [{\citenamefont {Boos}\ \emph {et~al.}(2003)\citenamefont {Boos},
  \citenamefont {Korepin},\ and\ \citenamefont
  {Smirnov}}]{BoosKorepinSmirnov2003}%
  \BibitemOpen
  \bibfield  {author} {\bibinfo {author} {\bibfnamefont {H.~E.}\ \bibnamefont
  {Boos}}, \bibinfo {author} {\bibfnamefont {V.~E.}\ \bibnamefont {Korepin}},\
  and\ \bibinfo {author} {\bibfnamefont {F.~A.}\ \bibnamefont {Smirnov}},\
  }\bibfield  {title} {\bibinfo {title} {Emptiness formation probability and
  quantum {Knizhnik}--{Zamolodchikov} equation},\ }\href
  {https://doi.org/10.1016/S0550-3213(03)00153-6} {\bibfield  {journal}
  {\bibinfo  {journal} {Nucl. Phys. B}\ }\textbf {\bibinfo {volume} {658}},\
  \bibinfo {pages} {417} (\bibinfo {year} {2003})},\ \Eprint
  {https://arxiv.org/abs/hep-th/0209246} {hep-th/0209246} \BibitemShut
  {NoStop}%
\bibitem [{\citenamefont {Sakai}\ \emph {et~al.}(2003)\citenamefont {Sakai},
  \citenamefont {Shiroishi}, \citenamefont {Nishiyama},\ and\ \citenamefont
  {Takahashi}}]{SakaiShiroishiNishiyamaTakahashi2003}%
  \BibitemOpen
  \bibfield  {author} {\bibinfo {author} {\bibfnamefont {K.}~\bibnamefont
  {Sakai}}, \bibinfo {author} {\bibfnamefont {M.}~\bibnamefont {Shiroishi}},
  \bibinfo {author} {\bibfnamefont {Y.}~\bibnamefont {Nishiyama}},\ and\
  \bibinfo {author} {\bibfnamefont {M.}~\bibnamefont {Takahashi}},\ }\bibfield
  {title} {\bibinfo {title} {Third-neighbor correlators of a one-dimensional
  spin-$1/2$ {Heisenberg} antiferromagnet},\ }\href
  {https://doi.org/10.1103/PhysRevE.67.065101} {\bibfield  {journal} {\bibinfo
  {journal} {Phys. Rev. E}\ }\textbf {\bibinfo {volume} {67}},\ \bibinfo
  {pages} {065101} (\bibinfo {year} {2003})},\ \Eprint
  {https://arxiv.org/abs/cond-mat/0302564} {cond-mat/0302564} \BibitemShut
  {NoStop}%
\bibitem [{\citenamefont {Boos}\ \emph
  {et~al.}(2006{\natexlab{a}})\citenamefont {Boos}, \citenamefont {Jimbo},
  \citenamefont {Miwa}, \citenamefont {Smirnov},\ and\ \citenamefont
  {Takeyama}}]{BJMST2006rqKZ}%
  \BibitemOpen
  \bibfield  {author} {\bibinfo {author} {\bibfnamefont {H.}~\bibnamefont
  {Boos}}, \bibinfo {author} {\bibfnamefont {M.}~\bibnamefont {Jimbo}},
  \bibinfo {author} {\bibfnamefont {T.}~\bibnamefont {Miwa}}, \bibinfo {author}
  {\bibfnamefont {F.}~\bibnamefont {Smirnov}},\ and\ \bibinfo {author}
  {\bibfnamefont {Y.}~\bibnamefont {Takeyama}},\ }\bibfield  {title} {\bibinfo
  {title} {Reduced {qKZ} equation and correlation functions of the {XXZ}
  model},\ }\href {https://doi.org/10.1007/s00220-005-1430-6} {\bibfield
  {journal} {\bibinfo  {journal} {Commun. Math. Phys.}\ }\textbf {\bibinfo
  {volume} {261}},\ \bibinfo {pages} {245} (\bibinfo {year}
  {2006}{\natexlab{a}})},\ \Eprint {https://arxiv.org/abs/hep-th/0412191}
  {hep-th/0412191} \BibitemShut {NoStop}%
\bibitem [{\citenamefont {Boos}\ \emph
  {et~al.}(2007{\natexlab{a}})\citenamefont {Boos}, \citenamefont {Jimbo},
  \citenamefont {Miwa}, \citenamefont {Smirnov},\ and\ \citenamefont
  {Takeyama}}]{BJMST2007HGS1}%
  \BibitemOpen
  \bibfield  {author} {\bibinfo {author} {\bibfnamefont {H.}~\bibnamefont
  {Boos}}, \bibinfo {author} {\bibfnamefont {M.}~\bibnamefont {Jimbo}},
  \bibinfo {author} {\bibfnamefont {T.}~\bibnamefont {Miwa}}, \bibinfo {author}
  {\bibfnamefont {F.}~\bibnamefont {Smirnov}},\ and\ \bibinfo {author}
  {\bibfnamefont {Y.}~\bibnamefont {Takeyama}},\ }\bibfield  {title} {\bibinfo
  {title} {Hidden {Grassmann} structure in the {XXZ} model},\ }\href
  {https://doi.org/10.1007/s00220-007-0202-x} {\bibfield  {journal} {\bibinfo
  {journal} {Commun. Math. Phys.}\ }\textbf {\bibinfo {volume} {272}},\
  \bibinfo {pages} {263} (\bibinfo {year} {2007}{\natexlab{a}})},\ \Eprint
  {https://arxiv.org/abs/hep-th/0606280} {hep-th/0606280} \BibitemShut
  {NoStop}%
\bibitem [{\citenamefont {Boos}\ \emph {et~al.}(2009)\citenamefont {Boos},
  \citenamefont {Jimbo}, \citenamefont {Miwa}, \citenamefont {Smirnov},\ and\
  \citenamefont {Takeyama}}]{BJMST2009HGS2}%
  \BibitemOpen
  \bibfield  {author} {\bibinfo {author} {\bibfnamefont {H.}~\bibnamefont
  {Boos}}, \bibinfo {author} {\bibfnamefont {M.}~\bibnamefont {Jimbo}},
  \bibinfo {author} {\bibfnamefont {T.}~\bibnamefont {Miwa}}, \bibinfo {author}
  {\bibfnamefont {F.}~\bibnamefont {Smirnov}},\ and\ \bibinfo {author}
  {\bibfnamefont {Y.}~\bibnamefont {Takeyama}},\ }\bibfield  {title} {\bibinfo
  {title} {Hidden {Grassmann} structure in the {XXZ} model {II}: creation
  operators},\ }\href {https://doi.org/10.1007/s00220-008-0617-z} {\bibfield
  {journal} {\bibinfo  {journal} {Commun. Math. Phys.}\ }\textbf {\bibinfo
  {volume} {286}},\ \bibinfo {pages} {875} (\bibinfo {year} {2009})},\ \Eprint
  {https://arxiv.org/abs/0801.1176} {0801.1176} \BibitemShut {NoStop}%
\bibitem [{\citenamefont {Jimbo}\ \emph {et~al.}(2009)\citenamefont {Jimbo},
  \citenamefont {Miwa},\ and\ \citenamefont {Smirnov}}]{JMS2009HGS3}%
  \BibitemOpen
  \bibfield  {author} {\bibinfo {author} {\bibfnamefont {M.}~\bibnamefont
  {Jimbo}}, \bibinfo {author} {\bibfnamefont {T.}~\bibnamefont {Miwa}},\ and\
  \bibinfo {author} {\bibfnamefont {F.}~\bibnamefont {Smirnov}},\ }\bibfield
  {title} {\bibinfo {title} {Hidden {Grassmann} structure in the {XXZ} model
  {III}: introducing the {Matsubara} direction},\ }\href
  {https://doi.org/10.1088/1751-8113/42/30/304018} {\bibfield  {journal}
  {\bibinfo  {journal} {J. Phys. A}\ }\textbf {\bibinfo {volume} {42}},\
  \bibinfo {pages} {304018} (\bibinfo {year} {2009})},\ \Eprint
  {https://arxiv.org/abs/0811.0439} {0811.0439} \BibitemShut {NoStop}%
\bibitem [{\citenamefont {Aufgebauer}\ and\ \citenamefont
  {Kl{\"u}mper}(2012)}]{AufgebauerKlumper2012}%
  \BibitemOpen
  \bibfield  {author} {\bibinfo {author} {\bibfnamefont {B.}~\bibnamefont
  {Aufgebauer}}\ and\ \bibinfo {author} {\bibfnamefont {A.}~\bibnamefont
  {Kl{\"u}mper}},\ }\bibfield  {title} {\bibinfo {title} {Finite temperature
  correlation functions from discrete functional equations},\ }\href
  {https://doi.org/10.1088/1751-8113/45/34/345203} {\bibfield  {journal}
  {\bibinfo  {journal} {J. Phys. A}\ }\textbf {\bibinfo {volume} {45}},\
  \bibinfo {pages} {345203} (\bibinfo {year} {2012})},\ \Eprint
  {https://arxiv.org/abs/1205.5702} {1205.5702} \BibitemShut {NoStop}%
\bibitem [{\citenamefont {Boos}\ \emph
  {et~al.}(2006{\natexlab{b}})\citenamefont {Boos}, \citenamefont {Jimbo},
  \citenamefont {Miwa}, \citenamefont {Smirnov},\ and\ \citenamefont
  {Takeyama}}]{BJMST2006Algebraic}%
  \BibitemOpen
  \bibfield  {author} {\bibinfo {author} {\bibfnamefont {H.}~\bibnamefont
  {Boos}}, \bibinfo {author} {\bibfnamefont {M.}~\bibnamefont {Jimbo}},
  \bibinfo {author} {\bibfnamefont {T.}~\bibnamefont {Miwa}}, \bibinfo {author}
  {\bibfnamefont {F.}~\bibnamefont {Smirnov}},\ and\ \bibinfo {author}
  {\bibfnamefont {Y.}~\bibnamefont {Takeyama}},\ }\bibfield  {title} {\bibinfo
  {title} {Algebraic representation of correlation functions in integrable spin
  chains},\ }\href {https://doi.org/10.1007/s00023-006-0285-5} {\bibfield
  {journal} {\bibinfo  {journal} {Ann. Henri Poincar{\'e}}\ }\textbf {\bibinfo
  {volume} {7}},\ \bibinfo {pages} {1395} (\bibinfo {year}
  {2006}{\natexlab{b}})},\ \Eprint {https://arxiv.org/abs/hep-th/0601132}
  {hep-th/0601132} \BibitemShut {NoStop}%
\bibitem [{\citenamefont {Boos}\ \emph
  {et~al.}(2005{\natexlab{a}})\citenamefont {Boos}, \citenamefont {Shiroishi},\
  and\ \citenamefont {Takahashi}}]{BoosShiroishiTakahashi2005}%
  \BibitemOpen
  \bibfield  {author} {\bibinfo {author} {\bibfnamefont {H.~E.}\ \bibnamefont
  {Boos}}, \bibinfo {author} {\bibfnamefont {M.}~\bibnamefont {Shiroishi}},\
  and\ \bibinfo {author} {\bibfnamefont {M.}~\bibnamefont {Takahashi}},\
  }\bibfield  {title} {\bibinfo {title} {First principle approach to
  correlation functions of spin-1/2 {Heisenberg} chain: fourth-neighbor
  correlators},\ }\href {https://doi.org/10.1016/j.nuclphysb.2005.01.041}
  {\bibfield  {journal} {\bibinfo  {journal} {Nucl. Phys. B}\ }\textbf
  {\bibinfo {volume} {712}},\ \bibinfo {pages} {573} (\bibinfo {year}
  {2005}{\natexlab{a}})},\ \Eprint {https://arxiv.org/abs/hep-th/0410039}
  {hep-th/0410039} \BibitemShut {NoStop}%
\bibitem [{\citenamefont {Sato}\ \emph {et~al.}(2005)\citenamefont {Sato},
  \citenamefont {Shiroishi},\ and\ \citenamefont
  {Takahashi}}]{SatoShiroishiTakahashi2005}%
  \BibitemOpen
  \bibfield  {author} {\bibinfo {author} {\bibfnamefont {J.}~\bibnamefont
  {Sato}}, \bibinfo {author} {\bibfnamefont {M.}~\bibnamefont {Shiroishi}},\
  and\ \bibinfo {author} {\bibfnamefont {M.}~\bibnamefont {Takahashi}},\
  }\bibfield  {title} {\bibinfo {title} {Correlation functions of the spin-1/2
  anti-ferromagnetic {Heisenberg} chain: exact calculation via the generating
  function},\ }\href {https://doi.org/10.1016/j.nuclphysb.2005.08.045}
  {\bibfield  {journal} {\bibinfo  {journal} {Nucl. Phys. B}\ }\textbf
  {\bibinfo {volume} {729}},\ \bibinfo {pages} {441} (\bibinfo {year}
  {2005})},\ \Eprint {https://arxiv.org/abs/hep-th/0507290} {hep-th/0507290}
  \BibitemShut {NoStop}%
\bibitem [{\citenamefont {Sato}\ \emph {et~al.}(2006)\citenamefont {Sato},
  \citenamefont {Shiroishi},\ and\ \citenamefont
  {Takahashi}}]{SatoShiroishiTakahashi2006}%
  \BibitemOpen
  \bibfield  {author} {\bibinfo {author} {\bibfnamefont {J.}~\bibnamefont
  {Sato}}, \bibinfo {author} {\bibfnamefont {M.}~\bibnamefont {Shiroishi}},\
  and\ \bibinfo {author} {\bibfnamefont {M.}~\bibnamefont {Takahashi}},\
  }\bibfield  {title} {\bibinfo {title} {Exact evaluation of density matrix
  elements for the {Heisenberg} chain},\ }\href
  {https://doi.org/10.1088/1742-5468/2006/12/P12017} {\bibfield  {journal}
  {\bibinfo  {journal} {J. Stat. Mech.}\ }\textbf {\bibinfo {volume} {2006}},\
  \bibinfo {pages} {P12017} (\bibinfo {year} {2006})},\ \Eprint
  {https://arxiv.org/abs/hep-th/0611057} {hep-th/0611057} \BibitemShut
  {NoStop}%
\bibitem [{\citenamefont {Boos}\ \emph
  {et~al.}(2007{\natexlab{b}})\citenamefont {Boos}, \citenamefont
  {G{\"o}hmann}, \citenamefont {Kl{\"u}mper},\ and\ \citenamefont
  {Suzuki}}]{BoosGoehmannKlumperSuzuki2007}%
  \BibitemOpen
  \bibfield  {author} {\bibinfo {author} {\bibfnamefont {H.~E.}\ \bibnamefont
  {Boos}}, \bibinfo {author} {\bibfnamefont {F.}~\bibnamefont {G{\"o}hmann}},
  \bibinfo {author} {\bibfnamefont {A.}~\bibnamefont {Kl{\"u}mper}},\ and\
  \bibinfo {author} {\bibfnamefont {J.}~\bibnamefont {Suzuki}},\ }\bibfield
  {title} {\bibinfo {title} {Factorization of the finite temperature
  correlation functions of the {XXZ} chain in a magnetic field},\ }\href
  {https://doi.org/10.1088/1751-8113/40/35/001} {\bibfield  {journal} {\bibinfo
   {journal} {J. Phys. A}\ }\textbf {\bibinfo {volume} {40}},\ \bibinfo {pages}
  {10699} (\bibinfo {year} {2007}{\natexlab{b}})},\ \Eprint
  {https://arxiv.org/abs/0705.2716} {0705.2716} \BibitemShut {NoStop}%
\bibitem [{\citenamefont {Boos}\ \emph {et~al.}(2008)\citenamefont {Boos},
  \citenamefont {Damerau}, \citenamefont {G{\"o}hmann}, \citenamefont
  {Kl{\"u}mper}, \citenamefont {Suzuki},\ and\ \citenamefont
  {Wei{\ss}e}}]{BoosDamerauGoehmann2008}%
  \BibitemOpen
  \bibfield  {author} {\bibinfo {author} {\bibfnamefont {H.~E.}\ \bibnamefont
  {Boos}}, \bibinfo {author} {\bibfnamefont {J.}~\bibnamefont {Damerau}},
  \bibinfo {author} {\bibfnamefont {F.}~\bibnamefont {G{\"o}hmann}}, \bibinfo
  {author} {\bibfnamefont {A.}~\bibnamefont {Kl{\"u}mper}}, \bibinfo {author}
  {\bibfnamefont {J.}~\bibnamefont {Suzuki}},\ and\ \bibinfo {author}
  {\bibfnamefont {A.}~\bibnamefont {Wei{\ss}e}},\ }\bibfield  {title} {\bibinfo
  {title} {Short-distance thermal correlations in the {XXZ} chain},\ }\href
  {https://doi.org/10.1088/1742-5468/2008/08/P08010} {\bibfield  {journal}
  {\bibinfo  {journal} {J. Stat. Mech.}\ }\textbf {\bibinfo {volume} {2008}},\
  \bibinfo {pages} {P08010} (\bibinfo {year} {2008})},\ \Eprint
  {https://arxiv.org/abs/0806.3953} {0806.3953} \BibitemShut {NoStop}%
\bibitem [{\citenamefont {Boos}\ and\ \citenamefont
  {G{\"o}hmann}(2009)}]{BoosGoehmann2009}%
  \BibitemOpen
  \bibfield  {author} {\bibinfo {author} {\bibfnamefont {H.}~\bibnamefont
  {Boos}}\ and\ \bibinfo {author} {\bibfnamefont {F.}~\bibnamefont
  {G{\"o}hmann}},\ }\bibfield  {title} {\bibinfo {title} {On the physical part
  of the factorized correlation functions of the {XXZ} chain},\ }\href
  {https://doi.org/10.1088/1751-8113/42/31/315001} {\bibfield  {journal}
  {\bibinfo  {journal} {J. Phys. A}\ }\textbf {\bibinfo {volume} {42}},\
  \bibinfo {pages} {315001} (\bibinfo {year} {2009})},\ \Eprint
  {https://arxiv.org/abs/0903.5043} {0903.5043} \BibitemShut {NoStop}%
\bibitem [{\citenamefont {Trippe}\ \emph {et~al.}(2010)\citenamefont {Trippe},
  \citenamefont {G{\"o}hmann},\ and\ \citenamefont
  {Kl{\"u}mper}}]{TrippeGoehmannKlumper2010}%
  \BibitemOpen
  \bibfield  {author} {\bibinfo {author} {\bibfnamefont {C.}~\bibnamefont
  {Trippe}}, \bibinfo {author} {\bibfnamefont {F.}~\bibnamefont
  {G{\"o}hmann}},\ and\ \bibinfo {author} {\bibfnamefont {A.}~\bibnamefont
  {Kl{\"u}mper}},\ }\bibfield  {title} {\bibinfo {title} {Short-distance
  thermal correlations in the massive {XXZ} chain},\ }\href
  {https://doi.org/10.1140/epjb/e2009-00417-7} {\bibfield  {journal} {\bibinfo
  {journal} {Eur. Phys. J. B}\ }\textbf {\bibinfo {volume} {73}},\ \bibinfo
  {pages} {253} (\bibinfo {year} {2010})},\ \Eprint
  {https://arxiv.org/abs/0908.2232} {0908.2232} \BibitemShut {NoStop}%
\bibitem [{\citenamefont {Sato}\ \emph {et~al.}(2011)\citenamefont {Sato},
  \citenamefont {Aufgebauer}, \citenamefont {Boos}, \citenamefont
  {G{\"o}hmann}, \citenamefont {Kl{\"u}mper}, \citenamefont {Takahashi},\ and\
  \citenamefont
  {Trippe}}]{SatoAufgebauerBoosGoehmannKlumperTakahashiTrippe2011}%
  \BibitemOpen
  \bibfield  {author} {\bibinfo {author} {\bibfnamefont {J.}~\bibnamefont
  {Sato}}, \bibinfo {author} {\bibfnamefont {B.}~\bibnamefont {Aufgebauer}},
  \bibinfo {author} {\bibfnamefont {H.}~\bibnamefont {Boos}}, \bibinfo {author}
  {\bibfnamefont {F.}~\bibnamefont {G{\"o}hmann}}, \bibinfo {author}
  {\bibfnamefont {A.}~\bibnamefont {Kl{\"u}mper}}, \bibinfo {author}
  {\bibfnamefont {M.}~\bibnamefont {Takahashi}},\ and\ \bibinfo {author}
  {\bibfnamefont {C.}~\bibnamefont {Trippe}},\ }\bibfield  {title} {\bibinfo
  {title} {Computation of static {Heisenberg}-chain correlators: control over
  length and temperature dependence},\ }\href
  {https://doi.org/10.1103/PhysRevLett.106.257201} {\bibfield  {journal}
  {\bibinfo  {journal} {Phys. Rev. Lett.}\ }\textbf {\bibinfo {volume} {106}},\
  \bibinfo {pages} {257201} (\bibinfo {year} {2011})},\ \Eprint
  {https://arxiv.org/abs/1105.4447} {1105.4447} \BibitemShut {NoStop}%
\bibitem [{\citenamefont {Smirnov}(2021)}]{Smirnov2021QuantumGroup}%
  \BibitemOpen
  \bibfield  {author} {\bibinfo {author} {\bibfnamefont {F.}~\bibnamefont
  {Smirnov}},\ }\bibfield  {title} {\bibinfo {title} {Exact density matrix for
  quantum group invariant sector of {XXZ} model},\ }in\ \href
  {https://doi.org/10.1007/978-3-030-78148-4_20} {\emph {\bibinfo {booktitle}
  {Representation Theory, Mathematical Physics, and Integrable Systems}}},\
  \bibinfo {series and number} {Progress in Mathematics},\ \bibinfo {editor}
  {edited by\ \bibinfo {editor} {\bibfnamefont {A.}~\bibnamefont {Alekseev}},
  \bibinfo {editor} {\bibfnamefont {E.}~\bibnamefont {Frenkel}}, \bibinfo
  {editor} {\bibfnamefont {M.}~\bibnamefont {Rosso}}, \bibinfo {editor}
  {\bibfnamefont {B.}~\bibnamefont {Webster}},\ and\ \bibinfo {editor}
  {\bibfnamefont {M.}~\bibnamefont {Yakimov}}}\ (\bibinfo  {publisher}
  {Springer International Publishing},\ \bibinfo {address} {Cham},\ \bibinfo
  {year} {2021})\ pp.\ \bibinfo {pages} {585--615},\ \Eprint
  {https://arxiv.org/abs/1804.08974} {1804.08974} \BibitemShut {NoStop}%
\bibitem [{\citenamefont {G{\"o}hmann}\ \emph {et~al.}(2021)\citenamefont
  {G{\"o}hmann}, \citenamefont {Kleinem{\"u}hl},\ and\ \citenamefont
  {Wei{\ss}e}}]{GoehmannKleinemuehlWeisse2021}%
  \BibitemOpen
  \bibfield  {author} {\bibinfo {author} {\bibfnamefont {F.}~\bibnamefont
  {G{\"o}hmann}}, \bibinfo {author} {\bibfnamefont {R.}~\bibnamefont
  {Kleinem{\"u}hl}},\ and\ \bibinfo {author} {\bibfnamefont {A.}~\bibnamefont
  {Wei{\ss}e}},\ }\bibfield  {title} {\bibinfo {title} {Fourth-neighbour
  two-point functions of the {XXZ} chain and the {Fermionic} basis approach},\
  }\href {https://doi.org/10.1088/1751-8121/ac200a} {\bibfield  {journal}
  {\bibinfo  {journal} {J. Phys. A}\ }\textbf {\bibinfo {volume} {54}},\
  \bibinfo {pages} {414001} (\bibinfo {year} {2021})},\ \Eprint
  {https://arxiv.org/abs/2104.10071} {2104.10071} \BibitemShut {NoStop}%
\bibitem [{\citenamefont {Boos}\ \emph
  {et~al.}(2005{\natexlab{b}})\citenamefont {Boos}, \citenamefont {Jimbo},
  \citenamefont {Miwa}, \citenamefont {Smirnov},\ and\ \citenamefont
  {Takeyama}}]{BJMST2005EightVertex}%
  \BibitemOpen
  \bibfield  {author} {\bibinfo {author} {\bibfnamefont {H.}~\bibnamefont
  {Boos}}, \bibinfo {author} {\bibfnamefont {M.}~\bibnamefont {Jimbo}},
  \bibinfo {author} {\bibfnamefont {T.}~\bibnamefont {Miwa}}, \bibinfo {author}
  {\bibfnamefont {F.}~\bibnamefont {Smirnov}},\ and\ \bibinfo {author}
  {\bibfnamefont {Y.}~\bibnamefont {Takeyama}},\ }\bibfield  {title} {\bibinfo
  {title} {Traces on the {Sklyanin} algebra and correlation functions of the
  eight-vertex model},\ }\href {https://doi.org/10.1088/0305-4470/38/35/003}
  {\bibfield  {journal} {\bibinfo  {journal} {J. Phys. A}\ }\textbf {\bibinfo
  {volume} {38}},\ \bibinfo {pages} {7629} (\bibinfo {year}
  {2005}{\natexlab{b}})},\ \Eprint {https://arxiv.org/abs/hep-th/0504072}
  {hep-th/0504072} \BibitemShut {NoStop}%
\bibitem [{\citenamefont {Mesty{\'a}n}\ and\ \citenamefont
  {Pozsgay}(2014)}]{MestyanPozsgay2014}%
  \BibitemOpen
  \bibfield  {author} {\bibinfo {author} {\bibfnamefont {M.}~\bibnamefont
  {Mesty{\'a}n}}\ and\ \bibinfo {author} {\bibfnamefont {B.}~\bibnamefont
  {Pozsgay}},\ }\bibfield  {title} {\bibinfo {title} {Short distance
  correlators in the {XXZ} spin chain for arbitrary string distributions},\
  }\href {https://doi.org/10.1088/1742-5468/2014/09/P09020} {\bibfield
  {journal} {\bibinfo  {journal} {J. Stat. Mech.}\ }\textbf {\bibinfo {volume}
  {2014}},\ \bibinfo {pages} {P09020} (\bibinfo {year} {2014})},\ \Eprint
  {https://arxiv.org/abs/1405.0232} {1405.0232} \BibitemShut {NoStop}%
\bibitem [{\citenamefont {Pozsgay}(2017)}]{Pozsgay2017Excited}%
  \BibitemOpen
  \bibfield  {author} {\bibinfo {author} {\bibfnamefont {B.}~\bibnamefont
  {Pozsgay}},\ }\bibfield  {title} {\bibinfo {title} {Excited state
  correlations of the finite {Heisenberg} chain},\ }\href
  {https://doi.org/10.1088/1751-8121/aa5344} {\bibfield  {journal} {\bibinfo
  {journal} {J. Phys. A}\ }\textbf {\bibinfo {volume} {50}},\ \bibinfo {pages}
  {074006} (\bibinfo {year} {2017})},\ \Eprint
  {https://arxiv.org/abs/1605.09347} {1605.09347} \BibitemShut {NoStop}%
\bibitem [{\citenamefont {Borsi}\ \emph {et~al.}(2020)\citenamefont {Borsi},
  \citenamefont {Pozsgay},\ and\ \citenamefont
  {Pristy{\'a}k}}]{BorsiPozsgayPristyak2020}%
  \BibitemOpen
  \bibfield  {author} {\bibinfo {author} {\bibfnamefont {M.}~\bibnamefont
  {Borsi}}, \bibinfo {author} {\bibfnamefont {B.}~\bibnamefont {Pozsgay}},\
  and\ \bibinfo {author} {\bibfnamefont {L.}~\bibnamefont {Pristy{\'a}k}},\
  }\bibfield  {title} {\bibinfo {title} {Current operators in {Bethe} ansatz
  and generalized hydrodynamics: an exact quantum-classical correspondence},\
  }\href {https://doi.org/10.1103/PhysRevX.10.011054} {\bibfield  {journal}
  {\bibinfo  {journal} {Phys. Rev. X}\ }\textbf {\bibinfo {volume} {10}},\
  \bibinfo {pages} {011054} (\bibinfo {year} {2020})},\ \Eprint
  {https://arxiv.org/abs/1908.07320} {1908.07320} \BibitemShut {NoStop}%
\bibitem [{\citenamefont {Fukai}\ \emph {et~al.}(2024)\citenamefont {Fukai},
  \citenamefont {Kleinem{\"u}hl}, \citenamefont {Pozsgay},\ and\ \citenamefont
  {Vernier}}]{FukaiKleinemuehlPozsgayVernier2024}%
  \BibitemOpen
  \bibfield  {author} {\bibinfo {author} {\bibfnamefont {K.}~\bibnamefont
  {Fukai}}, \bibinfo {author} {\bibfnamefont {R.}~\bibnamefont
  {Kleinem{\"u}hl}}, \bibinfo {author} {\bibfnamefont {B.}~\bibnamefont
  {Pozsgay}},\ and\ \bibinfo {author} {\bibfnamefont {E.}~\bibnamefont
  {Vernier}},\ }\bibfield  {title} {\bibinfo {title} {On correlation functions
  in models related to the {Temperley--Lieb} algebra},\ }\href
  {https://doi.org/10.21468/SciPostPhys.16.1.003} {\bibfield  {journal}
  {\bibinfo  {journal} {SciPost Phys.}\ }\textbf {\bibinfo {volume} {16}},\
  \bibinfo {pages} {003} (\bibinfo {year} {2024})},\ \Eprint
  {https://arxiv.org/abs/2309.07472} {2309.07472} \BibitemShut {NoStop}%
\bibitem [{\citenamefont {Castro-Alvaredo}\ \emph {et~al.}(2016)\citenamefont
  {Castro-Alvaredo}, \citenamefont {Doyon},\ and\ \citenamefont
  {Yoshimura}}]{CastroAlvaredoDoyonYoshimura2016}%
  \BibitemOpen
  \bibfield  {author} {\bibinfo {author} {\bibfnamefont {O.~A.}\ \bibnamefont
  {Castro-Alvaredo}}, \bibinfo {author} {\bibfnamefont {B.}~\bibnamefont
  {Doyon}},\ and\ \bibinfo {author} {\bibfnamefont {T.}~\bibnamefont
  {Yoshimura}},\ }\bibfield  {title} {\bibinfo {title} {Emergent hydrodynamics
  in integrable quantum systems out of equilibrium},\ }\href
  {https://doi.org/10.1103/PhysRevX.6.041065} {\bibfield  {journal} {\bibinfo
  {journal} {Phys. Rev. X}\ }\textbf {\bibinfo {volume} {6}},\ \bibinfo {pages}
  {041065} (\bibinfo {year} {2016})}\BibitemShut {NoStop}%
\bibitem [{\citenamefont {Bertini}\ \emph {et~al.}(2016)\citenamefont
  {Bertini}, \citenamefont {Collura}, \citenamefont {De~Nardis},\ and\
  \citenamefont {Fagotti}}]{BertiniColluraDeNardisFagotti2016}%
  \BibitemOpen
  \bibfield  {author} {\bibinfo {author} {\bibfnamefont {B.}~\bibnamefont
  {Bertini}}, \bibinfo {author} {\bibfnamefont {M.}~\bibnamefont {Collura}},
  \bibinfo {author} {\bibfnamefont {J.}~\bibnamefont {De~Nardis}},\ and\
  \bibinfo {author} {\bibfnamefont {M.}~\bibnamefont {Fagotti}},\ }\bibfield
  {title} {\bibinfo {title} {Transport in out-of-equilibrium {XXZ} chains:
  exact profiles of charges and currents},\ }\href
  {https://doi.org/10.1103/PhysRevLett.117.207201} {\bibfield  {journal}
  {\bibinfo  {journal} {Phys. Rev. Lett.}\ }\textbf {\bibinfo {volume} {117}},\
  \bibinfo {pages} {207201} (\bibinfo {year} {2016})}\BibitemShut {NoStop}%
\bibitem [{\citenamefont {Pozsgay}(2020{\natexlab{a}})}]{Pozsgay2020Currents}%
  \BibitemOpen
  \bibfield  {author} {\bibinfo {author} {\bibfnamefont {B.}~\bibnamefont
  {Pozsgay}},\ }\bibfield  {title} {\bibinfo {title} {Current operators in
  integrable spin chains: lessons from long range deformations},\ }\href
  {https://doi.org/10.21468/SciPostPhys.8.2.016} {\bibfield  {journal}
  {\bibinfo  {journal} {SciPost Phys.}\ }\textbf {\bibinfo {volume} {8}},\
  \bibinfo {pages} {016} (\bibinfo {year} {2020}{\natexlab{a}})},\ \Eprint
  {https://arxiv.org/abs/1910.12833} {1910.12833} \BibitemShut {NoStop}%
\bibitem [{\citenamefont {Pozsgay}(2020{\natexlab{b}})}]{Pozsgay2020Algebraic}%
  \BibitemOpen
  \bibfield  {author} {\bibinfo {author} {\bibfnamefont {B.}~\bibnamefont
  {Pozsgay}},\ }\bibfield  {title} {\bibinfo {title} {Algebraic construction of
  current operators in integrable spin chains},\ }\href
  {https://doi.org/10.1103/PhysRevLett.125.070602} {\bibfield  {journal}
  {\bibinfo  {journal} {Phys. Rev. Lett.}\ }\textbf {\bibinfo {volume} {125}},\
  \bibinfo {pages} {070602} (\bibinfo {year} {2020}{\natexlab{b}})},\ \Eprint
  {https://arxiv.org/abs/2005.06242} {2005.06242} \BibitemShut {NoStop}%
\bibitem [{\citenamefont {Borsi}\ \emph {et~al.}(2021)\citenamefont {Borsi},
  \citenamefont {Pozsgay},\ and\ \citenamefont
  {Pristy{\'a}k}}]{BorsiPristyakPozsgay2021}%
  \BibitemOpen
  \bibfield  {author} {\bibinfo {author} {\bibfnamefont {M.}~\bibnamefont
  {Borsi}}, \bibinfo {author} {\bibfnamefont {B.}~\bibnamefont {Pozsgay}},\
  and\ \bibinfo {author} {\bibfnamefont {L.}~\bibnamefont {Pristy{\'a}k}},\
  }\bibfield  {title} {\bibinfo {title} {Current operators in integrable
  models: a review},\ }\href {https://doi.org/10.1088/1742-5468/ac0f6b}
  {\bibfield  {journal} {\bibinfo  {journal} {J. Stat. Mech.}\ }\textbf
  {\bibinfo {volume} {2021}},\ \bibinfo {pages} {094001} (\bibinfo {year}
  {2021})},\ \Eprint {https://arxiv.org/abs/2103.12160} {2103.12160}
  \BibitemShut {NoStop}%
\bibitem [{\citenamefont {Pristy{\'a}k}\ and\ \citenamefont
  {Pozsgay}(2023)}]{PristyakPozsgay2023}%
  \BibitemOpen
  \bibfield  {author} {\bibinfo {author} {\bibfnamefont {L.}~\bibnamefont
  {Pristy{\'a}k}}\ and\ \bibinfo {author} {\bibfnamefont {B.}~\bibnamefont
  {Pozsgay}},\ }\bibfield  {title} {\bibinfo {title} {Current mean values in
  the {XYZ} model},\ }\href {https://doi.org/10.21468/SciPostPhys.14.6.158}
  {\bibfield  {journal} {\bibinfo  {journal} {SciPost Phys.}\ }\textbf
  {\bibinfo {volume} {14}},\ \bibinfo {pages} {158} (\bibinfo {year} {2023})},\
  \Eprint {https://arxiv.org/abs/2211.00698} {2211.00698} \BibitemShut
  {NoStop}%
\bibitem [{\citenamefont {Pozsgay}\ \emph {et~al.}(2020)\citenamefont
  {Pozsgay}, \citenamefont {Jiang},\ and\ \citenamefont
  {Tak{\'a}cs}}]{PozsgayJiangTakacs2020}%
  \BibitemOpen
  \bibfield  {author} {\bibinfo {author} {\bibfnamefont {B.}~\bibnamefont
  {Pozsgay}}, \bibinfo {author} {\bibfnamefont {Y.}~\bibnamefont {Jiang}},\
  and\ \bibinfo {author} {\bibfnamefont {G.}~\bibnamefont {Tak{\'a}cs}},\
  }\bibfield  {title} {\bibinfo {title} {{$T\bar{T}$}-deformation and long
  range spin chains},\ }\href {https://doi.org/10.1007/JHEP03(2020)092}
  {\bibfield  {journal} {\bibinfo  {journal} {J. High Energy Phys.}\ }\textbf
  {\bibinfo {volume} {2020}}\bibfield  {number} {\bibinfo  {number} { (03)},\
  \bibinfo {pages} {92}},\ }\Eprint {https://arxiv.org/abs/1911.11118}
  {1911.11118} \BibitemShut {NoStop}%
\bibitem [{\citenamefont {Fukai}(2026)}]{Fukai2026}%
  \BibitemOpen
  \bibfield  {author} {\bibinfo {author} {\bibfnamefont {K.}~\bibnamefont
  {Fukai}},\ }\href@noop {} {\bibinfo {title} {Calculating correlation
  functions in integrable spin chains from local conserved charges and
  currents}} (\bibinfo {year} {2026}),\ \Eprint
  {https://arxiv.org/abs/2611.20181} {arXiv:2611.20181 [cond-mat.stat-mech]}
  \BibitemShut {NoStop}%
\bibitem [{\citenamefont {Temperley}\ and\ \citenamefont
  {Lieb}(1971)}]{TemperleyLieb1971}%
  \BibitemOpen
  \bibfield  {author} {\bibinfo {author} {\bibfnamefont {H.~N.~V.}\
  \bibnamefont {Temperley}}\ and\ \bibinfo {author} {\bibfnamefont {E.~H.}\
  \bibnamefont {Lieb}},\ }\bibfield  {title} {\bibinfo {title} {Relations
  between the `percolation' and `colouring' problem and other graph-theoretical
  problems associated with regular planar lattices: some exact results for the
  `percolation' problem},\ }\href {https://doi.org/10.1098/rspa.1971.0067}
  {\bibfield  {journal} {\bibinfo  {journal} {Proc. R. Soc. Lond. A}\ }\textbf
  {\bibinfo {volume} {322}},\ \bibinfo {pages} {251} (\bibinfo {year}
  {1971})}\BibitemShut {NoStop}%
\bibitem [{Note1()}]{Note1}%
  \BibitemOpen
  \bibinfo {note} {We call an operator local if it is independent of $L$ and
  its range is bounded independently of $L$. Throughout this Letter we work at
  finite $L$: for any fixed finite set of charges $Q_1,\protect \ldots ,Q_s$,
  we take $L$ large enough that the charges commute and the supports of the
  local operators in each identity do not wrap around the chain.}\BibitemShut
  {Stop}%
\bibitem [{Note2()}]{Note2}%
  \BibitemOpen
  \bibinfo {note} {In terms of the original basis, the new one-forms are
  $\protect \mathrm {d}\protect \tilde t_0\equiv -U\protect \,\protect \mathrm
  {d}t_0$ and $\protect \mathrm {d}\protect \tilde t_\alpha \equiv \protect
  \mathrm {d}t_\alpha $ ($\alpha \protect \ne 0$). They anticommute and satisfy
  $\comm {U}{A(x)}\protect \,\protect \mathrm {d}t_0=[A(x)-A(x+1)]\protect
  \,\protect \mathrm {d}\protect \tilde t_0$ and $\protect \mathrm {d}\protect
  \tilde t_0\protect \,A(x)=A(x+1)\protect \,\protect \mathrm {d}\protect
  \tilde t_0$. Since $\comm {Q_\mu }{U}=0$ implies $\protect \mathrm {d}U=0$,
  the $\protect \mathrm {d}\protect \tilde t_\mu $ are closed, so the Leibniz
  rule gives $\protect \mathrm {d}X=\DOTSB \sum@ \slimits@ _I\protect \mathrm
  {d}X_I\wedge \protect \mathrm {d}\protect \tilde t_I$ for $X=\DOTSB \sum@
  \slimits@ _I X_I\protect \,\protect \mathrm {d}\protect \tilde t_I$. Because
  $\protect \mathrm {d}$ and $\wedge $ are unchanged, Theorem~\ref {thm:factor}
  still applies to closed forms written in this basis. On an eigenstate $\ket
  {E}$ with $U\ket {E}=u_E\ket {E}$, $\protect \mathrm {d}\protect \tilde
  t_0\ket {E}=(-u_E\protect \,\protect \mathrm {d}t_0)\ket {E}$, so $\mel
  {E}{X}{E}$ differs from $\DOTSB \sum@ \slimits@ _I\ev {X_I}\protect
  \,\protect \mathrm {d}t_I$ only by a factor of $-u_E$ in terms containing
  $\protect \mathrm {d}t_0$. Since $\protect \mathrm {d}t_0\wedge \protect
  \mathrm {d}t_0=0$, this factor appears once in each such term on both sides
  of Eq.~\protect \eqref {eq:factor} and cancels; hence Theorem~\ref
  {thm:factor} remains valid for $\ev {X}=\DOTSB \sum@ \slimits@ _I\ev
  {X_I}\protect \,\protect \mathrm {d}t_I$, and we omit the tilde.}\BibitemShut
  {Stop}%
\bibitem [{Note3()}]{Note3}%
  \BibitemOpen
  \bibinfo {note} {In Ref.~\cite [Eqs.~(4) and~(6)]{Fukai2026}, the rows for
  the charges $Q_1,Q_2,\protect \ldots $ are indexed from $0$ by $\protect
  \mathcal {J}_{r0}=q_{r+1}$ and $\protect \mathcal {J}_{rc}=J_{r+1,c}$; here
  row $r$ carries $q_r$ and $J_{r\alpha }$, with the same column
  labels.}\BibitemShut {Stop}%
\bibitem [{Note4()}]{Note4}%
  \BibitemOpen
  \bibinfo {note} {More generally, replacing $\partial _g q_\alpha $ by local
  densities $\delta q_\alpha $ yields a local closed two-form whenever $\delta
  Q_\alpha =\DOTSB \sum@ \slimits@ _x\delta q_\alpha (x)$ satisfy $\comm
  {Q_\alpha }{\delta Q_\beta }-\comm {Q_\beta }{\delta Q_\alpha }=0$ (so that
  $Q_\alpha +\varepsilon \protect \,\delta Q_\alpha $ commute to first order in
  $\varepsilon $). Conversely, summing Eq.~\protect \eqref {eq:K-closed} for
  $\mu =0$ over $x$ shows that, for any local closed two-form $K$, the
  operators $\delta Q_\alpha =\DOTSB \sum@ \slimits@ _x K_{0\alpha }(x)$
  satisfy this condition. In particular, $\delta Q_\alpha =\comm {G}{Q_\alpha
  }$ satisfies this condition by the Jacobi identity~\cite
  {BargheerBeisertLoebbert2009} whenever $\comm {G}{Q_\alpha }$ is a sum of
  local densities; three standard choices of $G$ are: (i) a local sum $G=\DOTSB
  \sum@ \slimits@ _x a(x)$, for which $K$ is exact (e.g., $\protect \mathrm
  {d}(a\protect \,\protect \mathrm {d}t_0)$) up to a scalar two-form; (ii) the
  boost generator $G=\DOTSB \sum@ \slimits@ _x x\protect \,q_r(x)$, giving
  $K=\protect \mathcal {J}_r\wedge \protect \mathrm {d}t_0$; and (iii) the
  bilocal generator $G=\DOTSB \sum@ \slimits@ _{x<y}q_r(x)q_{r'}(y)$, giving
  $K=-\protect \mathcal {J}_r\wedge \protect \mathcal {J}_{r'}$ (with (ii) and
  (iii) holding up to exact and scalar two-forms on the infinite chain, taking
  traceless currents and the bulk terms of $\comm {G}{Q_\alpha }$). Likewise, a
  linear change of basis $\delta Q_\alpha =\DOTSB \sum@ \slimits@ _r c_{\alpha
  r}Q_r$ gives $K=\DOTSB \sum@ \slimits@ _{\alpha ,r}c_{\alpha r}\protect
  \,\protect \mathcal {J}_r\wedge \protect \mathrm {d}t_\alpha $ up to exact
  and scalar two-forms; hence none of these standard deformations yields a
  closed two-form beyond products of $\protect \mathcal {J}_r$ and $\protect
  \mathrm {d}t_\mu $.}\BibitemShut {Stop}%
\bibitem [{Note5()}]{Note5}%
  \BibitemOpen
  \bibinfo {note} {The auxiliary one-forms $\protect \mathrm {d}s_r$ correspond
  to adding zero operators to the set $\{Q_\mu \}$, leaving $\protect \mathrm
  {d}$ unchanged on operators and Theorem~\ref {thm:factor} valid.}\BibitemShut
  {Stop}%
\bibitem [{\citenamefont {Tetel'man}(1982)}]{Tetelman1982}%
  \BibitemOpen
  \bibfield  {author} {\bibinfo {author} {\bibfnamefont {M.~G.}\ \bibnamefont
  {Tetel'man}},\ }\bibfield  {title} {\bibinfo {title} {Lorentz group for
  two-dimensional integrable lattice systems},\ }\href@noop {} {\bibfield
  {journal} {\bibinfo  {journal} {Sov. Phys. JETP}\ }\textbf {\bibinfo {volume}
  {55}},\ \bibinfo {pages} {306} (\bibinfo {year} {1982})}\BibitemShut
  {NoStop}%
\bibitem [{\citenamefont {Grabowski}\ and\ \citenamefont
  {Mathieu}(1995)}]{GrabowskiMathieu1995}%
  \BibitemOpen
  \bibfield  {author} {\bibinfo {author} {\bibfnamefont {M.~P.}\ \bibnamefont
  {Grabowski}}\ and\ \bibinfo {author} {\bibfnamefont {P.}~\bibnamefont
  {Mathieu}},\ }\bibfield  {title} {\bibinfo {title} {Structure of the
  conservation laws in quantum integrable spin chains with short range
  interactions},\ }\href {https://doi.org/10.1006/aphy.1995.1101} {\bibfield
  {journal} {\bibinfo  {journal} {Ann. Phys.}\ }\textbf {\bibinfo {volume}
  {243}},\ \bibinfo {pages} {299} (\bibinfo {year} {1995})},\ \Eprint
  {https://arxiv.org/abs/hep-th/9411045} {hep-th/9411045} \BibitemShut
  {NoStop}%
\bibitem [{\citenamefont {Nienhuis}\ and\ \citenamefont
  {Huijgen}(2021)}]{NienhuisHuijgen2021}%
  \BibitemOpen
  \bibfield  {author} {\bibinfo {author} {\bibfnamefont {B.}~\bibnamefont
  {Nienhuis}}\ and\ \bibinfo {author} {\bibfnamefont {O.~E.}\ \bibnamefont
  {Huijgen}},\ }\bibfield  {title} {\bibinfo {title} {The local conserved
  quantities of the closed {XXZ} chain},\ }\href
  {https://doi.org/10.1088/1751-8121/ac0961} {\bibfield  {journal} {\bibinfo
  {journal} {J. Phys. A}\ }\textbf {\bibinfo {volume} {54}},\ \bibinfo {pages}
  {304001} (\bibinfo {year} {2021})},\ \Eprint
  {https://arxiv.org/abs/2104.01851} {2104.01851} \BibitemShut {NoStop}%
\bibitem [{Note6()}]{Note6}%
  \BibitemOpen
  \bibinfo {note} {We include the magnetization $Q_z=\DOTSB \sum@ \slimits@
  _{j=1}^L\sigma ^z_j$ among the commuting charges defining $\partial \protect
  \mathcal A$.}\BibitemShut {Stop}%
\bibitem [{SM()}]{SM}%
  \BibitemOpen
  \href@noop {} {}\bibinfo {note} {See Supplemental Material for the proofs of
  Proposition~\ref{prop:xxz}, Theorem~\ref{thm:means}, and
  Corollaries~\ref{cor:currents} and~\ref{cor:anisotropy}, the Bethe-ansatz
  conventions, the identification with the two functions of
  Ref.~\cite{Pozsgay2017Excited}, and the equivalence to its Conjecture~1 for
  next-nearest-neighbor correlations, which includes
  Ref.~\cite{Korepin1982}}\BibitemShut {NoStop}%
\bibitem [{\citenamefont {Korepin}\ \emph {et~al.}(1994)\citenamefont
  {Korepin}, \citenamefont {Izergin}, \citenamefont {Essler},\ and\
  \citenamefont {Uglov}}]{KorepinIzerginEsslerUglov1994}%
  \BibitemOpen
  \bibfield  {author} {\bibinfo {author} {\bibfnamefont {V.~E.}\ \bibnamefont
  {Korepin}}, \bibinfo {author} {\bibfnamefont {A.~G.}\ \bibnamefont
  {Izergin}}, \bibinfo {author} {\bibfnamefont {F.~H.~L.}\ \bibnamefont
  {Essler}},\ and\ \bibinfo {author} {\bibfnamefont {D.~B.}\ \bibnamefont
  {Uglov}},\ }\bibfield  {title} {\bibinfo {title} {Correlation function of the
  spin-$1/2$ {XXX} antiferromagnet},\ }\href
  {https://doi.org/10.1016/0375-9601(94)90074-4} {\bibfield  {journal}
  {\bibinfo  {journal} {Phys. Lett. A}\ }\textbf {\bibinfo {volume} {190}},\
  \bibinfo {pages} {182} (\bibinfo {year} {1994})},\ \Eprint
  {https://arxiv.org/abs/cond-mat/9403066} {cond-mat/9403066} \BibitemShut
  {NoStop}%
\bibitem [{\citenamefont {Boos}\ and\ \citenamefont
  {Korepin}(2001)}]{BoosKorepin2001}%
  \BibitemOpen
  \bibfield  {author} {\bibinfo {author} {\bibfnamefont {H.~E.}\ \bibnamefont
  {Boos}}\ and\ \bibinfo {author} {\bibfnamefont {V.~E.}\ \bibnamefont
  {Korepin}},\ }\bibfield  {title} {\bibinfo {title} {Quantum spin chains and
  {Riemann} zeta function with odd arguments},\ }\href
  {https://doi.org/10.1088/0305-4470/34/26/301} {\bibfield  {journal} {\bibinfo
   {journal} {J. Phys. A}\ }\textbf {\bibinfo {volume} {34}},\ \bibinfo {pages}
  {5311} (\bibinfo {year} {2001})},\ \Eprint
  {https://arxiv.org/abs/hep-th/0104008} {hep-th/0104008} \BibitemShut
  {NoStop}%
\bibitem [{Note7()}]{Note7}%
  \BibitemOpen
  \bibinfo {note} {We take $\Delta $ generic and the roots $\lambda _j$
  distinct modulo $\pi $, with $\protect \mathrm e^{\protect \mathrm i
  p(\lambda _j)}$ and $\protect \mathcal S(\lambda _j-\lambda _k)$ finite and
  nonzero and $\det G\protect \ne 0$.}\BibitemShut {Stop}%
\bibitem [{Note8()}]{Note8}%
  \BibitemOpen
  \bibinfo {note} {The magnetization $Q_z=\DOTSB \sum@ \slimits@ _{j=1}^L\sigma
  ^z_j$ has $M$-magnon eigenvalue $L-2M=L+\DOTSB \sum@ \slimits@
  _{j=1}^M\epsilon _z(\lambda _j)$, so in Eq.~\protect \eqref {eq:pform-means}
  $\protect \mathcal {J}_z$ has $C_0^{\protect \mathcal {J}_z}=\protect \mathrm
  {d}t_0$ and $C_1^{\protect \mathcal {J}_z}=\epsilon _z=-2$.}\BibitemShut
  {Stop}%
\bibitem [{\citenamefont {Anshelevich}(1980)}]{Anshelevich1980}%
  \BibitemOpen
  \bibfield  {author} {\bibinfo {author} {\bibfnamefont {V.~V.}\ \bibnamefont
  {Anshelevich}},\ }\bibfield  {title} {\bibinfo {title} {First integrals and
  stationary states for quantum {Heisenberg} spin dynamics},\ }\href
  {https://doi.org/10.1007/BF01018468} {\bibfield  {journal} {\bibinfo
  {journal} {Theor. Math. Phys.}\ }\textbf {\bibinfo {volume} {43}},\ \bibinfo
  {pages} {350} (\bibinfo {year} {1980})}\BibitemShut {NoStop}%
\bibitem [{\citenamefont {Grabowski}\ and\ \citenamefont
  {Mathieu}(1994)}]{GrabowskiMathieu1994}%
  \BibitemOpen
  \bibfield  {author} {\bibinfo {author} {\bibfnamefont {M.~P.}\ \bibnamefont
  {Grabowski}}\ and\ \bibinfo {author} {\bibfnamefont {P.}~\bibnamefont
  {Mathieu}},\ }\bibfield  {title} {\bibinfo {title} {Quantum integrals of
  motion for the {Heisenberg} spin chain},\ }\href
  {https://doi.org/10.1142/S0217732394002057} {\bibfield  {journal} {\bibinfo
  {journal} {Mod. Phys. Lett. A}\ }\textbf {\bibinfo {volume} {9}},\ \bibinfo
  {pages} {2197} (\bibinfo {year} {1994})},\ \Eprint
  {https://arxiv.org/abs/hep-th/9403149} {hep-th/9403149} \BibitemShut
  {NoStop}%
\bibitem [{\citenamefont {Nozawa}\ and\ \citenamefont
  {Fukai}(2020)}]{NozawaFukai2020}%
  \BibitemOpen
  \bibfield  {author} {\bibinfo {author} {\bibfnamefont {Y.}~\bibnamefont
  {Nozawa}}\ and\ \bibinfo {author} {\bibfnamefont {K.}~\bibnamefont {Fukai}},\
  }\bibfield  {title} {\bibinfo {title} {Explicit construction of local
  conserved quantities in the {XYZ} spin-1/2 chain},\ }\href
  {https://doi.org/10.1103/PhysRevLett.125.090602} {\bibfield  {journal}
  {\bibinfo  {journal} {Phys. Rev. Lett.}\ }\textbf {\bibinfo {volume} {125}},\
  \bibinfo {pages} {090602} (\bibinfo {year} {2020})},\ \Eprint
  {https://arxiv.org/abs/2003.02856} {2003.02856} \BibitemShut {NoStop}%
\bibitem [{\citenamefont {Nozawa}(2022)}]{Nozawa2022Thesis}%
  \BibitemOpen
  \bibfield  {author} {\bibinfo {author} {\bibfnamefont {Y.}~\bibnamefont
  {Nozawa}},\ }\emph {\bibinfo {title} {Study of an extensive number of local
  conserved quantities and their currents in the {XYZ} spin-1/2 chain}},\ \href
  {https://doi.org/10.15083/0002008962} {Ph.D. thesis},\ \bibinfo  {school}
  {The University of Tokyo} (\bibinfo {year} {2022})\BibitemShut {NoStop}%
\bibitem [{\citenamefont {Yamada}\ and\ \citenamefont
  {Fukai}(2023)}]{YamadaFukai2023}%
  \BibitemOpen
  \bibfield  {author} {\bibinfo {author} {\bibfnamefont {K.}~\bibnamefont
  {Yamada}}\ and\ \bibinfo {author} {\bibfnamefont {K.}~\bibnamefont {Fukai}},\
  }\bibfield  {title} {\bibinfo {title} {Matrix product operator
  representations for the local conserved quantities of the {Heisenberg}
  chain},\ }\href {https://doi.org/10.21468/SciPostPhysCore.6.4.069} {\bibfield
   {journal} {\bibinfo  {journal} {SciPost Phys. Core}\ }\textbf {\bibinfo
  {volume} {6}},\ \bibinfo {pages} {069} (\bibinfo {year} {2023})},\ \Eprint
  {https://arxiv.org/abs/2306.03431} {2306.03431} \BibitemShut {NoStop}%
\bibitem [{\citenamefont {Fukai}\ and\ \citenamefont
  {Yamada}(2026)}]{FukaiYamada2026}%
  \BibitemOpen
  \bibfield  {author} {\bibinfo {author} {\bibfnamefont {K.}~\bibnamefont
  {Fukai}}\ and\ \bibinfo {author} {\bibfnamefont {K.}~\bibnamefont {Yamada}},\
  }\href@noop {} {\bibinfo {title} {Matrix product operator representations for
  the local conserved quantities of the spin-$1/2$ {XYZ} chain}} (\bibinfo
  {year} {2026}),\ \Eprint {https://arxiv.org/abs/2601.09245}
  {arXiv:2601.09245} \BibitemShut {NoStop}%
\bibitem [{\citenamefont {Fukai}(2023)}]{Fukai2023Hubbard}%
  \BibitemOpen
  \bibfield  {author} {\bibinfo {author} {\bibfnamefont {K.}~\bibnamefont
  {Fukai}},\ }\bibfield  {title} {\bibinfo {title} {All local conserved
  quantities of the one-dimensional {Hubbard} model},\ }\href
  {https://doi.org/10.1103/PhysRevLett.131.256704} {\bibfield  {journal}
  {\bibinfo  {journal} {Phys. Rev. Lett.}\ }\textbf {\bibinfo {volume} {131}},\
  \bibinfo {pages} {256704} (\bibinfo {year} {2023})},\ \Eprint
  {https://arxiv.org/abs/2301.03621} {2301.03621} \BibitemShut {NoStop}%
\bibitem [{\citenamefont {Fukai}(2024{\natexlab{a}})}]{Fukai2024Thesis}%
  \BibitemOpen
  \bibfield  {author} {\bibinfo {author} {\bibfnamefont {K.}~\bibnamefont
  {Fukai}},\ }\emph {\bibinfo {title} {Study of local conserved quantities in
  the one-dimensional {Hubbard} model}},\ \href
  {https://doi.org/10.15083/0002012655} {Ph.D. thesis},\ \bibinfo  {school}
  {The University of Tokyo} (\bibinfo {year} {2024}{\natexlab{a}}),\ \Eprint
  {https://arxiv.org/abs/2402.08924} {arXiv:2402.08924} \BibitemShut {NoStop}%
\bibitem [{\citenamefont
  {Fukai}(2024{\natexlab{b}})}]{Fukai2024HubbardCompleteness}%
  \BibitemOpen
  \bibfield  {author} {\bibinfo {author} {\bibfnamefont {K.}~\bibnamefont
  {Fukai}},\ }\bibfield  {title} {\bibinfo {title} {Proof of completeness of
  the local conserved quantities in the one-dimensional {Hubbard} model},\
  }\href {https://doi.org/10.1007/s10955-024-03267-y} {\bibfield  {journal}
  {\bibinfo  {journal} {J. Stat. Phys.}\ }\textbf {\bibinfo {volume} {191}},\
  \bibinfo {pages} {70} (\bibinfo {year} {2024}{\natexlab{b}})},\ \Eprint
  {https://arxiv.org/abs/2309.09354} {2309.09354} \BibitemShut {NoStop}%
\bibitem [{\citenamefont {Fukai}\ \emph {et~al.}(2026)\citenamefont {Fukai},
  \citenamefont {Pozsgay},\ and\ \citenamefont
  {Vona}}]{FukaiPozsgayVona2026II}%
  \BibitemOpen
  \bibfield  {author} {\bibinfo {author} {\bibfnamefont {K.}~\bibnamefont
  {Fukai}}, \bibinfo {author} {\bibfnamefont {B.}~\bibnamefont {Pozsgay}},\
  and\ \bibinfo {author} {\bibfnamefont {I.}~\bibnamefont {Vona}},\ }\href@noop
  {} {\bibinfo {title} {Solving models with generalized free fermions {II}:
  Path-product expansion and conserved charges}} (\bibinfo {year} {2026}),\
  \Eprint {https://arxiv.org/abs/2605.31453} {arXiv:2605.31453} \BibitemShut
  {NoStop}%
\bibitem [{\citenamefont {Sanatani}\ and\ \citenamefont
  {Shiraishi}(2026)}]{SanataniShiraishi2026}%
  \BibitemOpen
  \bibfield  {author} {\bibinfo {author} {\bibfnamefont {M.}~\bibnamefont
  {Sanatani}}\ and\ \bibinfo {author} {\bibfnamefont {N.}~\bibnamefont
  {Shiraishi}},\ }\href@noop {} {\bibinfo {title} {Violating the all-or-nothing
  picture of local charges in non-{Hermitian} bosonic chains}} (\bibinfo {year}
  {2026}),\ \Eprint {https://arxiv.org/abs/2603.10972} {arXiv:2603.10972}
  \BibitemShut {NoStop}%
\bibitem [{\citenamefont {Iwasaki}\ and\ \citenamefont
  {Katsura}(2026)}]{IwasakiKatsura2026}%
  \BibitemOpen
  \bibfield  {author} {\bibinfo {author} {\bibfnamefont {T.}~\bibnamefont
  {Iwasaki}}\ and\ \bibinfo {author} {\bibfnamefont {H.}~\bibnamefont
  {Katsura}},\ }\href@noop {} {\bibinfo {title} {Conserved quantities in a
  bosonic tight-binding chain with non-{Hermitian} quartic terms}} (\bibinfo
  {year} {2026}),\ \Eprint {https://arxiv.org/abs/2609.14556}
  {arXiv:2609.14556} \BibitemShut {NoStop}%
\bibitem [{\citenamefont {Bargheer}\ \emph {et~al.}(2009)\citenamefont
  {Bargheer}, \citenamefont {Beisert},\ and\ \citenamefont
  {Loebbert}}]{BargheerBeisertLoebbert2009}%
  \BibitemOpen
  \bibfield  {author} {\bibinfo {author} {\bibfnamefont {T.}~\bibnamefont
  {Bargheer}}, \bibinfo {author} {\bibfnamefont {N.}~\bibnamefont {Beisert}},\
  and\ \bibinfo {author} {\bibfnamefont {F.}~\bibnamefont {Loebbert}},\
  }\bibfield  {title} {\bibinfo {title} {Long-range deformations for integrable
  spin chains},\ }\href {https://doi.org/10.1088/1751-8113/42/28/285205}
  {\bibfield  {journal} {\bibinfo  {journal} {J. Phys. A}\ }\textbf {\bibinfo
  {volume} {42}},\ \bibinfo {pages} {285205} (\bibinfo {year} {2009})},\
  \Eprint {https://arxiv.org/abs/0902.0956} {0902.0956} \BibitemShut {NoStop}%
\bibitem [{\citenamefont {Korepin}(1982)}]{Korepin1982}%
  \BibitemOpen
  \bibfield  {author} {\bibinfo {author} {\bibfnamefont {V.~E.}\ \bibnamefont
  {Korepin}},\ }\bibfield  {title} {\bibinfo {title} {Calculation of norms of
  {Bethe} wave functions},\ }\href {https://doi.org/10.1007/BF01212176}
  {\bibfield  {journal} {\bibinfo  {journal} {Commun. Math. Phys.}\ }\textbf
  {\bibinfo {volume} {86}},\ \bibinfo {pages} {391} (\bibinfo {year}
  {1982})}\BibitemShut {NoStop}%
\end{thebibliography}%

\clearpage
\onecolumngrid
\begin{center}
\textbf{\large Supplemental Material for\\[2pt] ``Calculating correlation functions in integrable spin chains from local closed differential forms''}
\end{center}
\twocolumngrid

\setcounter{secnumdepth}{1}
\setcounter{section}{0}
\setcounter{equation}{0}
\setcounter{theorem}{0}
\renewcommand{\thesection}{S\arabic{section}}
\renewcommand{\theequation}{S\arabic{equation}}
\renewcommand{\theHequation}{S\arabic{equation}}
\renewcommand{\thetheorem}{S\arabic{theorem}}
\renewcommand{\theHtheorem}{S\arabic{theorem}}

\section{Proof of \texorpdfstring{Proposition~\ref{prop:xxz}}{Proposition 4}}\label{sm:xxz-decomp}

We take site indices modulo $L$, evaluate operators at site $1$ when the site index is omitted, and set
\begin{equation*}
 T_{mn}=\sigma^x_m\sigma^x_n+\sigma^y_m\sigma^y_n,\quad
 D_{mn}=\mathrm i(\sigma^y_m\sigma^x_n-\sigma^x_m\sigma^y_n).
\end{equation*}
Expanding $q_2=\comm{q_1(1)}{q_1(2)}$ gives $q_2=-2\sigma^z_2D_{13}+\Delta K_{02}$ with $K_{02}=\partial_\Delta q_2=2(D_{12}\sigma^z_3+\sigma^z_1D_{23})$.
Solving Eq.~\eqref{eq:K} with $\mel{0}{K_{12}}{0}=0$ gives
\begin{align}\label{eq:kxxz}
 \tfrac14 K_{12}
 ={}&D_{01}D_{23}+\sigma^z_0 T_{-1,1}\sigma^z_2+T_{02}-2K_{01}\notag\\
 &-\Delta(2T_{12}+T_{01}+\sigma^z_{-1}T_{01}\sigma^z_2).
\end{align}

For the currents in Eqs.~\eqref{eq:xxz-z1z3} and~\eqref{eq:xxz-t13}, put
\begin{align*}
 A_j&=\comm{q_1(j-1)}{q_2(j)},\\
 R_j&=4(1+\Delta^2)T_{j,j+1}+8\Delta K_{01}(j).
\end{align*}
Equation~\eqref{eq:current} with $\mel{0}{J_{r\alpha}}{0}=0$ gives
\begin{align*}
 J_{21}&=A_1-R_1,\\
 J_{12}&=A_0+A_1+R_0+R_1-8\Delta(T_{02}+\sigma^z_0\sigma^z_2-1).
\end{align*}

\emph{Next-nearest neighbors.---}
In $2J_{21}-J_{12}$ the four-site terms give the lattice difference $A_1-A_0$.
For $K_{12}$, adding $2\partial_1(D_{12}\sigma^z_3)$ cancels the four-site terms modulo the subspace $\partial_0\mathcal A$ of lattice differences.
Thus, modulo $\partial_0\mathcal A$,
\begin{align}
 K_{12}+2\partial_1(D_{12}\sigma^z_3)
 &\equiv 8(T_{13}-\sigma^z_1\sigma^z_3+1)-16\Delta T_{12},\label{eq:sm-nnn-diff}\\
 2J_{21}-J_{12}
 &\equiv 8\Delta(T_{13}+\sigma^z_1\sigma^z_3-1)\notag\\
 &\quad-16(\Delta^2+1)T_{12}-32\Delta K_{01}.\label{eq:sm-nnn-sum}
\end{align}
Modulo $\partial\mathcal A$, the commutator in Eq.~\eqref{eq:sm-nnn-diff} drops out.
Subtracting $\Delta$ times Eq.~\eqref{eq:sm-nnn-diff} from Eq.~\eqref{eq:sm-nnn-sum} isolates $16\Delta(\sigma^z_1\sigma^z_3-1)$.
Adding it instead isolates $16\Delta T_{13}$, and $T_{13}-2\sigma^x_1\sigma^x_3=-\tfrac{\mathrm i}{4}\comm{Q_z}{\sigma^x_1\sigma^y_3+\sigma^y_1\sigma^x_3}\in\partial\mathcal A$ with $Q_z=\sum_{j=1}^L\sigma^z_j$.
Using $T_{12}=q_1-\Delta K_{01}$ gives Eqs.~\eqref{eq:xxz-z1z3} and~\eqref{eq:xxz-t13}.

\emph{Three consecutive sites.---}
To prove Eq.~\eqref{eq:xxz-zzz}, we first put $\calJ_z$ on the left in $\calP_{z;012}$ and $\calP_{z\alpha;0\beta}$ modulo $\partial\mathcal A$.
Writing $(X)_C$ for the coefficient of $\bd t_C$ in a form $X$, Eq.~\eqref{eq:omega-expand} gives $2\calP_{z;012}=(\calJ_z\wedge K+K\wedge\calJ_z)_{012}$ and $2\calP_{z\alpha;0\beta}=(\calJ_\alpha\wedge\calJ_z-\calJ_z\wedge\calJ_\alpha)_{0\beta}$.
Since $\calJ_z(x)-\calJ_z(x+1)=\bd\sigma^z_x$, shifting the site of $\calJ_z$ inside a product with any local closed $p$-form $Y$ changes it by an exact form, whose coefficients lie in $\partial\mathcal A$.
Choose $x$ far enough from site $1$ that the operator coefficients of $\calJ_z(x)$ and $\calJ_z(x+1)$ commute with those of $Y(1)$ and $Y(2)$.
For $0\in C$, compare the terms in $(Y(1)\wedge\calJ_z(x))_C$ and $(-1)^p(\calJ_z(x+1)\wedge Y(1))_C$.
They coincide if $\bd t_0$ comes from $Y$ and differ by a one-site translation if it comes from $\calJ_z$.
Returning $\calJ_z$ to site $1$ therefore gives $(Y\wedge\calJ_z)_C\equiv(-1)^p(\calJ_z\wedge Y)_C\pmod{\partial\mathcal A}$, so $\calP_{z;012}\equiv(\calJ_z\wedge K)_{012}$ and $\calP_{z\alpha;0\beta}\equiv-(\calJ_z\wedge\calJ_\alpha)_{0\beta}$ modulo $\partial\mathcal A$.

We now reduce the three products with $\calJ_z$ on the left modulo $\partial_0\mathcal A$.
By Eq.~\eqref{eq:mixed}, $(\calJ_z\wedge K)_{012}=\sigma^z_1 K_{12}(2)-J_{z1}K_{02}+J_{z2}K_{01}$, where Eq.~\eqref{eq:current} gives the magnetization currents $J_{z1}=2D_{01}$ and
\begin{equation*}
 J_{z2}=4[\Delta T_{01}(\sigma^z_{-1}+\sigma^z_2)-\sigma^z_0T_{-1,1}-\sigma^z_1T_{02}].
\end{equation*}
Using $\sigma^z_m D_{mn}=D_{mn}\sigma^z_n=T_{mn}$, $\sigma^z_m T_{mn}=T_{mn}\sigma^z_n=D_{mn}$, and $D_{01}D_{12}=T_{02}-\sigma^z_1 D_{02}$, we expand the three terms of $(\calJ_z\wedge K)_{012}$ as
\begin{align*}
 \tfrac14\sigma^z_1 K_{12}(2)&=T_{12}D_{34}+T_{02}\sigma^z_3+D_{13}-2\sigma^z_1 K_{01}(2)\\
 &\quad-\Delta(2\sigma^z_1 T_{23}+D_{12}+\sigma^z_0 D_{12}\sigma^z_3),\\
 -\tfrac14 J_{z1}K_{02}&=-T_{01}D_{23}-T_{02}\sigma^z_3+\sigma^z_1 D_{02}\sigma^z_3,\\
 \tfrac14 J_{z2}K_{01}&=-D_{02}-\sigma^z_0 D_{-1,1}\sigma^z_2\\
 &\quad+\Delta(D_{01}+\sigma^z_{-1}D_{01}\sigma^z_2)-\tfrac14 J_{z2}.
\end{align*}
Summing these lines cancels $T_{02}\sigma^z_3$ and five pairs of translates modulo $\partial_0\mathcal A$, leaving
\begin{equation}\label{eq:sm-rel1}
 (\calJ_z\wedge K)_{012}+J_{z2}\equiv-8\sigma^z_1 K_{01}(2)-8\Delta\sigma^z_1 T_{23}.
\end{equation}

The remaining products are $(\calJ_z\wedge\calJ_1)_{02}=\sigma^z_1 J_{12}(2)-J_{z2}q_1$ and $(\calJ_z\wedge\calJ_2)_{01}=\sigma^z_1 J_{21}(2)-J_{z1}q_2$.
We subtract twice the second from the first and add $2\partial_1 D_{13}$ to cancel the four-site terms modulo $\partial_0\mathcal A$.
Collecting translates gives
\begin{align}
 &(\calJ_z\wedge\calJ_1)_{02}-2(\calJ_z\wedge\calJ_2)_{01}+2\partial_1 D_{13}-\Delta J_{z2}\notag\\
 &\quad\equiv 24\Delta\sigma^z_1 K_{01}(2)+4(3\Delta^2+2)\sigma^z_1 T_{23}\notag\\
 &\qquad+4(2-\Delta^2)T_{12}\sigma^z_3,\label{eq:sm-rel2}\\
 &\partial_1 D_{12}\equiv 2\Delta(\sigma^z_1 T_{23}-T_{12}\sigma^z_3).\label{eq:sm-rel3}
\end{align}
Adding $(\Delta^2+2)$ times Eq.~\eqref{eq:sm-rel1} to $\Delta$ times Eq.~\eqref{eq:sm-rel2} and eliminating $\sigma^z_1 T_{23}-T_{12}\sigma^z_3$ by Eq.~\eqref{eq:sm-rel3} yields
\begin{align*}
 &(\Delta^2+2)(\calJ_z\wedge K)_{012}+\Delta(\calJ_z\wedge\calJ_1)_{02}-2\Delta(\calJ_z\wedge\calJ_2)_{01}\\
 &\quad+2J_{z2}+\partial_1[2\Delta D_{13}+(4-2\Delta^2)D_{12}]\\
 &\qquad\equiv 16(\Delta^2-1)\sigma^z_1 K_{01}(2)\pmod{\partial_0\mathcal A}.
\end{align*}
Since $\sigma^z_1 K_{01}(2)=\sigma^z_1\sigma^z_2\sigma^z_3-\sigma^z_1$, working modulo $\partial\mathcal A$ drops the commutator and replaces $(\calJ_z\wedge K)_{012}$, $(\calJ_z\wedge\calJ_1)_{02}$, and $(\calJ_z\wedge\calJ_2)_{01}$ by $\calP_{z;012}$, $-\calP_{z1;02}$, and $-\calP_{z2;01}$, giving Eq.~\eqref{eq:xxz-zzz}.

\section{Proof of \texorpdfstring{Theorem~\ref{thm:means}}{Theorem 5}}\label{sm:bethe}

\emph{Bethe equations and proof strategy.---}
For $\Delta=\cosh\eta$, the one-particle momentum $p(\lambda)$ and scattering amplitude $\mathcal S(\lambda)$ are~\cite[Eq.~(5.38)]{BorsiPozsgayPristyak2020}
\begin{equation}\label{eq:scat}
 \mathrm e^{\mathrm i p(\lambda)}=\frac{\sin(\lambda-\mathrm i\eta/2)}{\sin(\lambda+\mathrm i\eta/2)},\qquad
 \mathcal S(\lambda)=\frac{\sin(\lambda+\mathrm i\eta)}{\sin(\lambda-\mathrm i\eta)}.
\end{equation}
With $\epsilon_0(\lambda)=\mathrm i p(\lambda)$, the Bethe equations for an $M$-magnon eigenstate read $\mathrm e^{2\pi\mathrm i I_j}=1$, where
\begin{equation}\label{eq:bae}
 2\pi\mathrm i I_j=L\epsilon_0(\lambda_j)+\sum_{k\ne j}\log\mathcal S(\lambda_j-\lambda_k),
\end{equation}
and the Gaudin matrix $G_{jk}=2\pi\mathrm i\,\partial_{\lambda_k}I_j$ has entries
\begin{equation}\label{eq:gaudin}
 G_{jk}=\begin{cases}
 L\epsilon'_0(\lambda_j)+\sum_{l\ne j}\phi_{jl},&j=k,\\
 -\phi_{jk},&j\ne k,
 \end{cases}
\end{equation}
with $\phi_{jk}=(\log\mathcal S)'(\lambda_j-\lambda_k)$ for $j\ne k$.
Since $\mathcal S(-\lambda)=\mathcal S(\lambda)^{-1}$, $(\log\mathcal S)'$ is even, so $\phi_{jk}=\phi_{kj}$ and $G^{\mathsf T}=G$.
We rewrite Eq.~\eqref{eq:GVw} as
\begin{equation}\label{eq:wV}
 \sum_{k=1}^M G_{jk} V_k=\mathcal E'(\lambda_j),\qquad
 \mathcal E(\lambda)=\sum_{\mu=0}^s\epsilon_\mu(\lambda)\,\bd t_\mu ,
\end{equation}
where $\mathcal E'=\partial_\lambda\mathcal E$.
By the locality of the charge densities $q_\alpha$, each $\epsilon_\alpha(\lambda)$ is a Laurent polynomial in $\mathrm e^{\mathrm i p(\lambda)}$; by Eq.~\eqref{eq:scat}, each $\epsilon'_\mu(\lambda)$ is therefore rational in $\mathrm e^{\mathrm i\lambda}$, and $\phi_{jk}$ is rational in $\mathrm e^{\mathrm i\lambda_j}$ and $\mathrm e^{\mathrm i\lambda_k}$.

Removing one rapidity from a Bethe eigenstate generally violates Eq.~\eqref{eq:bae}.
We therefore replace the diagonal entries of $G$ by independent variables and prove Eq.~\eqref{eq:pform-means} by induction on $M$ through a polynomial identity in those variables.
Locality makes the remainder at each induction step independent of those variables, so we can choose them to make any vector with all components nonzero a null vector.
Varying this vector in the closedness condition yields both the truncation for $M>p$ and the kernels for $M\le p$.
We first state the required properties of the two sides in Lemmas~\ref{lem:lhs} and~\ref{lem:TJ} and prove Theorem~\ref{thm:means} from them, deferring the proof of Lemma~\ref{lem:lhs} via coordinate Bethe wave functions to the end of this section.

Set $A=\{1,\ldots,M\}$, $\boldsymbol\lambda=(\lambda_1,\ldots,\lambda_M)$, and $d=(d_1,\ldots,d_M)$, and define the symmetric matrix $\mathcal G$ by $\mathcal G_{ii}=d_i$ and $\mathcal G_{ij}=-\phi_{ij}$ ($i\ne j$).
For any subset $B\subseteq A$, we take the principal submatrix of $\mathcal G$ on $B$ without changing the remaining $d_j$ ($j\in B$).
Throughout this section, $\lambda_1,\ldots,\lambda_M$ are taken distinct modulo $\pi$ with $\mathrm e^{\mathrm i p(\lambda_i)}$ and $\mathcal S(\lambda_i-\lambda_j)$ finite and nonzero; in particular, these conditions hold for every regular Bethe eigenstate.

\begin{lemma}\label{lem:lhs}
Let $X$ be a local closed $p$-form with $p\ge0$, including $X=1$ for $p=0$.
For each $M\ge0$, there exists an $L$-independent scalar-valued $p$-form $P_A^X(d)$, polynomial in $d$ with coefficients rational in the $\mathrm e^{\mathrm i\lambda_i}$ and regular at all rapidities satisfying the conditions above.
It is symmetric under simultaneous permutations of the $(\lambda_i,d_i)$, satisfies $P_\varnothing^X=\mel{0}{X}{0}$, and obeys
\begin{gather}
 \partial_{d_i}P_A^X=P_{A\setminus\{i\}}^X
 \qquad(i\in A),\label{eq:locality}\\
 \mathcal G c=0\ (\text{all }c_i\ne0)\Rightarrow
 \biggl(\sum_{i\in A} c_i\mathcal E'(\lambda_i)\biggr)\wedge P_A^X=0.\label{eq:closed-d}
\end{gather}
In any regular $M$-magnon Bethe eigenstate, with $\ket{\boldsymbol\lambda}$ and $\bra{\boldsymbol\lambda}$ denoting its unnormalized coordinate Bethe eigenvectors defined below,
\begin{equation}\label{eq:f-phys}
 \bigl.P_A^X(d)\bigr|_{d_i=G_{ii}}
 =\biggl(\prod_{i=1}^M\epsilon'_0(\lambda_i)\biggr)
 \mel{\boldsymbol\lambda}{X}{\boldsymbol\lambda} .
\end{equation}
\end{lemma}

We next show that, after replacing $G$ by $\mathcal G$ and multiplying by $\det\mathcal G$, the exterior products in Eq.~\eqref{eq:pform-means} obey the same two relations.
For $\det\mathcal G\ne0$, let $V_1,\ldots,V_M$ solve $\sum_{k=1}^M\mathcal G_{jk}V_k=\mathcal E'(\lambda_j)$, which reduces to Eq.~\eqref{eq:wV} at $d_i=G_{ii}$, and write $V_j=\sum_{\mu=0}^s v_{\mu j}\,\bd t_\mu$.
For each subset $J\subseteq A$ taken in increasing order, define
\begin{equation}\label{eq:TJ}
 T_J^A=(\det\mathcal G)\bigwedge_{j\in J}V_j .
\end{equation}

\begin{lemma}\label{lem:TJ}
Each $T_J^A$ extends to a polynomial in $d$ with coefficients rational in the $\mathrm e^{\mathrm i\lambda_i}$.
Explicitly, for $J=\{j_1<\cdots<j_n\}$ and $\mu_1<\cdots<\mu_n$, the coefficient of $\bd t_{\mu_1}\wedge\cdots\wedge\bd t_{\mu_n}$ in $T_J^A$ is the determinant of the matrix obtained from $\mathcal G$ by replacing each column $j_a$ with $(\epsilon'_{\mu_a}(\lambda_i))_{i\in A}$; in particular, $T_\varnothing^A=\det\mathcal G$ and $T_A^A=\mathcal E'(\lambda_1)\wedge\cdots\wedge\mathcal E'(\lambda_M)$.
Moreover, $T_J^A$ satisfies
\begin{equation}\label{eq:TJ-local}
 \partial_{d_j}T_J^A=
 \begin{cases}
  T_J^{A\setminus\{j\}},&j\notin J,\\
  0,&j\in J,
 \end{cases}
\end{equation}
and, for any $c$ (including when $\det\mathcal G=0$),
\begin{equation}\label{eq:TJ-closed}
 \mathcal G c=0\Rightarrow
 \biggl(\sum_{i\in A}c_i\mathcal E'(\lambda_i)\biggr)\wedge T_J^A=0 .
\end{equation}
\end{lemma}

\begin{proof}
For $\det\mathcal G\ne0$, expanding Eq.~\eqref{eq:TJ} with $V_j=\sum_{\mu=0}^s v_{\mu j}\,\bd t_\mu$ gives the $\bd t_{\mu_1}\wedge\cdots\wedge\bd t_{\mu_n}$ coefficient of $T_J^A$ as $(\det\mathcal G)\det(v_{\mu_b,j_a})_{a,b=1}^n$.
Let $\mathcal W$ be the $M\times M$ matrix obtained from the identity matrix by replacing each column $j_b\in J$ with the column vector $\boldsymbol v_{\mu_b}=(v_{\mu_b,i})_{i\in A}$.
Expanding $\det\mathcal W$ along each unchanged column $k\notin J$ removes row and column $k$ with sign $+1$.
Thus
\begin{equation*}
 (\det\mathcal G)\det(v_{\mu_b,j_a})_{a,b=1}^n
 =(\det\mathcal G)\det\mathcal W
 =\det(\mathcal G\mathcal W).
\end{equation*}
In components, $\sum_l\mathcal G_{il}V_l=\mathcal E'(\lambda_i)$ reads $\mathcal G\boldsymbol v_\mu=\boldsymbol\epsilon'_\mu$, where $\boldsymbol\epsilon'_\mu=(\epsilon'_\mu(\lambda_i))_{i\in A}$.
Thus $\mathcal G\mathcal W$ agrees with $\mathcal G$ except in columns $j_b$, which are now $\boldsymbol\epsilon'_{\mu_b}$.
Its determinant is polynomial in $d$ with coefficients rational in the $\mathrm e^{\mathrm i\lambda_i}$, giving the desired extension.

If $j\in J$, the replacement removes $d_j$, so $\partial_{d_j}T_J^A=0$.
Otherwise $d_j$ occurs only in entry $(j,j)$, so $\partial_{d_j}$ leaves its cofactor, the corresponding determinant on $A\setminus\{j\}$.
This proves Eq.~\eqref{eq:TJ-local}.

For $\det\mathcal G\ne0$ and any $c$, symmetry of $\mathcal G$ gives
\begin{equation*}
 \sum_{i\in A}c_i\,\mathcal E'(\lambda_i)
 =\sum_{i,k\in A}c_i\mathcal G_{ik}V_k
 =\sum_{k\in A}(\mathcal G c)_k V_k .
\end{equation*}
We take the exterior product of both sides with $T_J^A$ on the right.
Since the $V_k$ are scalar-valued one-forms, $V_k\wedge V_j=-V_j\wedge V_k$ and $V_k\wedge V_k=0$.
Thus $V_k\wedge T_J^A$ vanishes for $k\in J$.
For $k\notin J$, inserting $V_k$ in increasing order in Eq.~\eqref{eq:TJ} gives one minus sign for each $j\in J$ with $j<k$.
Hence
\begin{equation}\label{eq:TJ-poly}
 \begin{aligned}
  &\sum_{i\in A}c_i\,\mathcal E'(\lambda_i)\wedge T_J^A\\
  &\qquad=\sum_{k\notin J}(-1)^{|\{j\in J{:}j<k\}|}(\mathcal G c)_k\,T_{J\cup\{k\}}^A .
 \end{aligned}
\end{equation}
Since both sides are polynomial in $d$ and agree whenever $\det\mathcal G\ne0$, Eq.~\eqref{eq:TJ-poly} holds for all $d$.
We may now set $\mathcal G c=0$ to obtain Eq.~\eqref{eq:TJ-closed}.
\end{proof}

\emph{Proof of Theorem~\ref{thm:means}.---}
We prove by induction on $M$ that there exist scalar-valued $(p-n)$-forms $C_n^X$ ($0\le n\le\min(M,p)$), independent of $L$ and $M$, antisymmetric in their arguments, and rational in the $\mathrm e^{\mathrm i\lambda_j}$, such that
\begin{equation}\label{eq:ext-exp}
 P_A^X(d)=\sum_{\substack{J\subseteq A\\ |J|\le p}}
 T_J^A\wedge C_{|J|}^X(\lambda_J),
\end{equation}
where $\lambda_J=(\lambda_j)_{j\in J}$ is taken in increasing order and each $C_n^X$ constructed at step $n\le p$ is reused for all $M>n$.
For $M=0$, since $T_\varnothing^\varnothing=1$, Eq.~\eqref{eq:ext-exp} holds with $C_0^X=P_\varnothing^X=\mel{0}{X}{0}$ by Lemma~\ref{lem:lhs}.

For $M\ge1$, assume that Eq.~\eqref{eq:ext-exp} holds for fewer than $M$ magnons, and define the remainder
\begin{equation*}
 R_A=P_A^X(d)-\sum_{\substack{J\subsetneq A\\ |J|\le p}}
 T_J^A\wedge C_{|J|}^X(\lambda_J).
\end{equation*}
By Eqs.~\eqref{eq:locality} and~\eqref{eq:TJ-local}, differentiating $R_A$ with respect to $d_j$ ($j\in A$) drops all terms with $j\in J$ and leaves the difference of the two sides of Eq.~\eqref{eq:ext-exp} on $A\setminus\{j\}$.
This difference vanishes by the induction hypothesis, so $\partial_{d_j}R_A=0$.
Thus $R_A$ is independent of $d$.
For any $c$ with all $c_i\ne0$, choosing $d_i=c_i^{-1}\sum_{j\ne i}\phi_{ij}c_j$ sets $\mathcal G c=0$ without changing $R_A$, and Eqs.~\eqref{eq:closed-d} and~\eqref{eq:TJ-closed} give $\bigl(\sum_{i\in A}c_i\mathcal E'(\lambda_i)\bigr)\wedge R_A=0$.
Because $R_A$ is independent of $d$ and therefore of $c$, varying a single component $c_i$ while keeping all components nonzero yields
\begin{equation}\label{eq:wR}
 \mathcal E'(\lambda_i)\wedge R_A=0\qquad(i\in A),
\end{equation}
which at $d_i=G_{ii}$ ($\det G\ne0$) is equivalent to $V_j\wedge R_A=0$ by Eq.~\eqref{eq:wV}.

Since at least $p+1$ of the $\epsilon'_\mu$ are linearly independent, $\min(M,p+1)$ of the $\mathcal E'(\lambda_i)$ are linearly independent at generic $\boldsymbol\lambda$.
In a basis of one-forms containing them, Eq.~\eqref{eq:wR} implies that every term of $R_A$ contains all of these $\mathcal E'(\lambda_i)$ as exterior factors.
For $M>p$, a $p$-form cannot contain $p+1$ linearly independent one-forms as exterior factors, so $R_A=0$ identically by rationality.
For $M\le p$, completing $\mathcal E'(\lambda_1),\ldots,\mathcal E'(\lambda_M)$ to a basis by a fixed subset of the $\bd t_\mu$ determines a $(p-M)$-form $C_M^X(\lambda_A)$ in those $\bd t_\mu$, rational in the $\mathrm e^{\mathrm i\lambda_j}$ and independent of $L$ and $d$, such that
\begin{equation*}
 R_A=\mathcal E'(\lambda_1)\wedge\cdots\wedge\mathcal E'(\lambda_M)\wedge C_M^X(\lambda_A)
 =T_A^A\wedge C_M^X(\lambda_A),
\end{equation*}
where the second equality uses Lemma~\ref{lem:TJ}.
Under simultaneous permutations of the $(\lambda_i,d_i)$, $P_A^X(d)$ is symmetric by Lemma~\ref{lem:lhs}, and the subtracted sum over proper subsets $J\subsetneq A$ is also symmetric because $T_J^A$ and $C_{|J|}^X(\lambda_J)$ acquire the same permutation sign, which cancels.
Hence $R_A$ is symmetric, and since $\mathcal E'(\lambda_1)\wedge\cdots\wedge\mathcal E'(\lambda_M)$ is antisymmetric and the complementary $\bd t_\mu$ are fixed, $C_M^X(\lambda_A)$ is antisymmetric, completing the induction.
At each step $M\le p$, any antisymmetric rational $(p-M)$-form $C_M^X$ giving the same product $\mathcal E'(\lambda_1)\wedge\cdots\wedge\mathcal E'(\lambda_M)\wedge C_M^X(\lambda_A)$ may be chosen before proceeding to $M+1$ (as used in Sec.~\ref{sm:corollaries}).

Finally, we specialize Eq.~\eqref{eq:ext-exp} to $d_i=G_{ii}$ on a regular $M$-magnon Bethe eigenstate $\ket{\boldsymbol\lambda}$.
Applying Eq.~\eqref{eq:ext-exp} to $X=1$ ($p=0$, $C_0^1=1$) gives $P_A^1(d)=T_\varnothing^A=\det\mathcal G$ by Lemma~\ref{lem:TJ}, so Eq.~\eqref{eq:f-phys} yields the norm formula $\bigl(\prod_{i=1}^M\epsilon'_0(\lambda_i)\bigr)\braket{\boldsymbol\lambda}=\det G$ (cf.\ Refs.~\cite{Korepin1982} and~\cite[Eq.~(5.29)]{BorsiPozsgayPristyak2020} for the algebraic Bethe ansatz).
For a general local closed $p$-form $X$, dividing Eq.~\eqref{eq:ext-exp} at $d_i=G_{ii}$ by this norm formula ($\det G\ne0$) via Eq.~\eqref{eq:f-phys} cancels $\prod_{i=1}^M\epsilon'_0(\lambda_i)$ and $\det G$ and yields Eq.~\eqref{eq:pform-means} for $\ev{X}=\mel{\boldsymbol\lambda}{X}{\boldsymbol\lambda}/\braket{\boldsymbol\lambda}$.
At regular roots where $\{\mathcal E'(\lambda_j):j\in J\}$ and the $\bd t_\mu$ chosen at step $|J|$ become linearly dependent for some $J\subseteq A$ ($1\le|J|\le p$), any poles of individual $C_n^X$ cancel in Eq.~\eqref{eq:ext-exp} because $P_A^X(d)$ is regular there by Lemma~\ref{lem:lhs}, so Eq.~\eqref{eq:pform-means} follows by continuity in $(\boldsymbol\lambda,d)$.

\emph{Off-diagonal matrix elements.---}
It remains to prove Lemma~\ref{lem:lhs}.
To decouple the diagonal entries of $G$ from $L$ while avoiding explicit powers of $L$ from summing coinciding plane waves, we first consider off-diagonal matrix elements between coordinate Bethe wave functions unconstrained by Eq.~\eqref{eq:bae}~\cite[Eq.~(2.8)]{BorsiPozsgayPristyak2020}.
For right rapidities $\boldsymbol\lambda$ and left rapidities $\boldsymbol\lambda'=(\lambda'_1,\ldots,\lambda'_M)$, set $\mathcal S_{ij}=\mathcal S(\lambda_i-\lambda_j)$ and $\widetilde{\mathcal S}_{ij}=\mathcal S(\lambda'_i-\lambda'_j)$.
The right wave function is
\begin{equation*}
 \begin{aligned}
  \ket{\boldsymbol\lambda}
  =\sum_{1\le x_1<\cdots<x_M\le L}\sum_{\tau\in S_M}
  &\biggl(\prod_{\substack{k<l\\ \tau_k>\tau_l}}
  \mathcal S_{\tau_l\tau_k}\biggr)\\
  &\times\mathrm e^{\mathrm i\sum_{k=1}^M p(\lambda_{\tau_k})x_k}\ket{x_1,\ldots,x_M},
 \end{aligned}
\end{equation*}
where $\ket{x_1,\ldots,x_M}$ has down spins at sites $x_1,\ldots,x_M$ and $\tau=(\tau_1,\ldots,\tau_M)$ runs over permutations of $A$; for $M=2$, the amplitude is $\mathrm e^{\mathrm i[p(\lambda_1)x_1+p(\lambda_2)x_2]}+\mathcal S_{12}\mathrm e^{\mathrm i[p(\lambda_2)x_1+p(\lambda_1)x_2]}$.
The left wave function $\bra{\boldsymbol\lambda'}$ has the same form with $\ket{x_1,\ldots,x_M}\to\bra{x_1,\ldots,x_M}$, $p(\lambda_i)\to -p(\lambda'_i)$, and $\mathcal S_{ij}\to\widetilde{\mathcal S}_{ij}^{-1}$.
Since the diagonal expectation value is translation invariant, we shift $X$ so that its coefficients $X_I$ are supported on $[1,\ell]$.
Set $z_i=\mathrm e^{\mathrm i p(\lambda_i)}$ and $\tilde z_i=\mathrm e^{\mathrm i p(\lambda'_i)}$, and define the unnormalized off-diagonal matrix element $\mathcal M_A^X=\sum_I\mel{\boldsymbol\lambda'}{X_I}{\boldsymbol\lambda}\,\bd t_I$ (with scalar $\bd t_I$).

\begin{lemma}\label{lem:offdiag}
There exists a polynomial $\mathcal M_A^X(a,b)$ in $a=(a_1,\ldots,a_M)$ and $b=(b_1,\ldots,b_M)$, at most linear in each variable and with $L$-independent coefficients rational in the $\mathrm e^{\mathrm i\lambda_i},\mathrm e^{\mathrm i\lambda'_j}$, that equals $\mathcal M_A^X$ at $a_i=z_i^L$ and $b_j=\tilde z_j^{-L}$ for all $L\ge\ell$.
Interchanging any adjacent pair $(\lambda_i,\lambda'_i,a_i,b_i)$ and $(\lambda_{i+1},\lambda'_{i+1},a_{i+1},b_{i+1})$ multiplies $\mathcal M_A^X(a,b)$ by $\widetilde{\mathcal S}_{i,i+1}/\mathcal S_{i,i+1}$.
Near $\boldsymbol\lambda'=\boldsymbol\lambda$, $\mathcal M_A^X(a,b)$ has only simple poles at $\tilde z_i=z_i$.
For $M\ge1$, its pole at $\lambda'_M=\lambda_M$ satisfies
\begin{equation}\label{eq:residue}
 \begin{aligned}
  &\bigl.(1-z_M/\tilde z_M)\mathcal M_A^X(a,b)\bigr|_{\lambda'_M=\lambda_M}\\
  &\qquad=(1-a_M b_M)\mathcal M_{A\setminus\{M\}}^X(a',b'),
 \end{aligned}
\end{equation}
where $a'_j=a_j\mathcal S_{jM}$ and $b'_j=b_j/\mathcal S(\lambda'_j-\lambda_M)$ for $j<M$.
\end{lemma}

\begin{proof}
Outside $[1,\ell]$, $X$ acts as the identity, so the bra and ket configurations coincide there; we split the sum over sites in $[\ell+1,L]$ into right and left half-lines to isolate the $L$ dependence.
Fix the right and left permutations and the number $m$ of down spins in $[\ell+1,L]$, and write $r_1,\ldots,r_m$ for the corresponding ratios $z_i/\tilde z_j$ in site order.
For every $L\ge\ell$,
\begin{equation}\label{eq:halfline}
 \begin{aligned}
  &\sum_{\ell<x_1<\cdots<x_m\le L}\prod_{l=1}^m r_l^{x_l}
  =\sum_{k=0}^m\biggl(\prod_{l=k+1}^m r_l\biggr)^L\\
  &\times\Biggl[\sum_{\ell<x_1<\cdots<x_k}\prod_{l=1}^k r_l^{x_l}\Biggr]
  \Biggl[\sum_{x_{k+1}<\cdots<x_m\le0}\prod_{l=k+1}^m r_l^{x_l}\Biggr],
 \end{aligned}
\end{equation}
where the brackets denote the rational analytic continuations of the iterated geometric sums,
\begin{equation}\label{eq:brackets}
 \frac{\prod_{l=1}^k r_l^{\ell+l}}{\prod_{j=1}^k\bigl(1-\prod_{l=j}^k r_l\bigr)},
 \quad
 \frac{\prod_{l=k+1}^m r_l}{\prod_{j=k+1}^m\bigl(\prod_{l=k+1}^j r_l-1\bigr)}.
\end{equation}
Summing over $x_1,\ldots,x_m$ in order gives $\sum_{k=0}^m\gamma_k\prod_{l>k}r_l^L$ for $L\ge\ell$, with rational coefficients $\gamma_k$ independent of $L$.
To isolate $\gamma_k$, take $|r_l|<1$ for $l\le k$ and $|r_l|>1$ for $l>k$.
Divide by $\prod_{l>k}r_l^L$ and let $L\to\infty$.
Only the $k$th term survives.
Taking $x_l-L$ as the summation variable for $l>k$ in the original sum gives $\gamma_k$ as the product of the two brackets.

Each $z_i^L$ and $\tilde z_j^{-L}$ occurs at most once in $\prod_{l>k}r_l^L$, so replacing $z_i^L\mapsto a_i$ and $\tilde z_j^{-L}\mapsto b_j$ gives the stated polynomial $\mathcal M_A^X(a,b)$.
Rationality follows from Eq.~\eqref{eq:scat}.
Moreover, $\mathcal S_{ij}$ is rational in $z_i,z_j$ since $z(\lambda)$ is a M\"obius transformation of $\mathrm e^{2\mathrm i\lambda}$.
Interchanging adjacent indices multiplies $\ket{\boldsymbol\lambda}$ by $\mathcal S_{i,i+1}^{-1}$ and $\bra{\boldsymbol\lambda'}$ by $\widetilde{\mathcal S}_{i,i+1}$ term by term, yielding the factor $\widetilde{\mathcal S}_{i,i+1}/\mathcal S_{i,i+1}$.

Individual terms in Eq.~\eqref{eq:brackets} contain denominators such as $1-\prod_{l=j}^k r_l$ ($j<k$) that can vanish at $\boldsymbol\lambda'=\boldsymbol\lambda$.
To show that these cancel in the sum over permutations, we regroup the brackets into overlaps on the two half-lines.
Fix the assignment of the bra and ket rapidities to $[1,\ell]$ and the two half-lines.
The scattering amplitudes between different regions and the monomials in $a,b$ are then independent of the permutations within each region.
Summing over these permutations gives the two half-line overlaps, with a shift by $\ell$ on the right.
On the right half-line, the $n$-magnon overlap $Z_n=\sum_{1\le x_1<\cdots<x_n}\bar\psi(x_1,\ldots,x_n)\psi(x_1,\ldots,x_n)$ converges for $|z_i|<1<|\tilde z_j|$ and obeys
\begin{equation}\label{eq:halfline-ids}
 \begin{aligned}
  (1-\zeta)Z_n&=\sum_{1<x_2<\cdots<x_n}\bar\psi(1,x')\psi(1,x'),\\
  (E-\widetilde E)Z_n&=2\sum_{1<x_2<\cdots<x_n}
  \bigl[\bar\psi(1,x')\psi(0,x')\\
  &\qquad\qquad\qquad-\bar\psi(0,x')\psi(1,x')\bigr],
 \end{aligned}
\end{equation}
where $\zeta=\prod_{i=1}^n z_i/\tilde z_i$, $x'=(x_2,\ldots,x_n)$, $\psi,\bar\psi$ are the right and left wave functions, and $E=\sum_i[2(z_i+z_i^{-1})-4\Delta]$, $\widetilde E$ are their eigenvalues on the infinite XXZ chain.
The first identity subtracts the overlap shifted by one site, while the second sums the difference of the eigenvalue equations on the infinite chain for $\psi$ and $\bar\psi$ over $1\le x_1<\cdots<x_n$, leaving only boundary hopping across $0\leftrightarrow1$.

We now show by induction on $n$ that, for finite nonzero $z_i,\tilde z_j,\mathcal S_{ij},\widetilde{\mathcal S}_{ij}$, the only poles of $Z_n$ are simple poles at $\tilde z_l=z_k$ ($1\le k,l\le n$).
For $n=1$, $Z_1=z_1/(\tilde z_1-z_1)$.
For $n\ge2$, fixing the rapidities at $x_1\in\{0,1\}$ writes both right-hand sides of Eq.~\eqref{eq:halfline-ids} in terms of $(n-1)$-magnon overlaps $Z_{n-1}$ (with coefficients built from $z_i^{\pm1},\tilde z_j^{\pm1},\mathcal S_{ij},\widetilde{\mathcal S}_{ij}^{-1}$), whose denominators contain no $1-\zeta$.
Since $1-\zeta$ is irreducible in $(z,\tilde z)$ for $n\ge2$ and $E-\widetilde E$ does not vanish identically at $\zeta=1$, the factor $1-\zeta$ cancels from $Z_n$, completing the induction.
Under $x_j\mapsto 1-x_{n+1-j}$, the overlap on the left half-line maps to $Z_n$ at $(z^{-1},\tilde z^{-1})$ up to a regular prefactor, so it has the same poles.
Since the two half-lines carry disjoint subsets of rapidities and the $z_i$ are distinct, $\mathcal M_A^X(a,b)$ has only simple poles at $\tilde z_i=z_i$ near $\boldsymbol\lambda'=\boldsymbol\lambda$.

Finally, to prove Eq.~\eqref{eq:residue}, take $\lambda'_M\to\lambda_M$ ($z_M/\tilde z_M\to1$) at generic remaining rapidities in Eqs.~\eqref{eq:halfline} and~\eqref{eq:brackets}.
A denominator in Eq.~\eqref{eq:brackets} vanishes only when both $\lambda_M$ and $\lambda'_M$ occupy the rightmost position $k$ of the right half-line (giving $1-r_k=1-z_M/\tilde z_M$) or the leftmost position $k+1$ of the left half-line (giving $r_{k+1}-1=-(1-z_M/\tilde z_M)$).
Multiplying by $1-z_M/\tilde z_M$ and letting $\lambda'_M\to\lambda_M$ leaves $+1$ times the first bracket without $r_k$ in the first case, and $-a_M b_M$ times the second bracket without $r_{k+1}$ in the second.
Since $M$ is the largest index, it forms inversions only with the remaining indices $j$ on the left half-line.
Each contributes $\mathcal S_{jM}$ in the ket and $\mathcal S(\lambda'_j-\lambda_M)^{-1}$ in the bra.
Absorbing these factors into the remaining variables $a_j,b_j$ on the left half-line gives $a'_j,b'_j$, and combining the $+1$ and $-a_M b_M$ terms yields Eq.~\eqref{eq:residue}.
\end{proof}

\begin{proof}[Proof of Lemma~\ref{lem:lhs}]
We construct $P_A^X(d)$ from $\mathcal M_A^X(a,b)$ by setting $\lambda'_i=\lambda_i+u_i$ with $u=(u_1,\ldots,u_M)$ and substituting
\begin{equation}\label{eq:lift}
 a_i=\prod_{j\ne i}\mathcal S_{ij}^{-1},\quad
 b_i=(1-d_i u_i)\prod_{j\ne i}\mathcal S(\lambda_i+u_i-\lambda_j).
\end{equation}
We obtain Eqs.~\eqref{eq:f-phys} and~\eqref{eq:closed-d} by taking $u\to0$ with different choices of $d$.
Only $\lambda_j$ is shifted in $b_j$, so $a'_j,b'_j$ in Eq.~\eqref{eq:residue} retain the form of Eq.~\eqref{eq:lift} with $\lambda_M$ removed and $d_j$ unchanged.
Clearing the simple poles of $\mathcal M_A^X(a,b)$ defines
\begin{equation*}
 F_A^X(u,d)=\biggl(\prod_{i=1}^M(1-z_i/\tilde z_i)\biggr)\mathcal M_A^X(a,b),
\end{equation*}
which is polynomial in $d$ (via $b$) with coefficients analytic in $u$ near $u=0$ by Lemma~\ref{lem:offdiag}.

We first show that $F_A^X/\prod_{i=1}^M u_i$ is analytic at $u=0$.
In Eq.~\eqref{eq:residue}, substitute Eq.~\eqref{eq:lift} except for $b_M$.
Multiplying by $\prod_{j<M}(1-z_j/\tilde z_j)$ gives $(1-a_M b_M)F_{A\setminus\{M\}}^X$ on the right.
At $u_M=0$, Eq.~\eqref{eq:lift} sets $b_M=a_M^{-1}$, so $F_A^X$ vanishes there.
The adjacent interchanges in Lemma~\ref{lem:offdiag} multiply $F_A^X$ by $\widetilde{\mathcal S}_{i,i+1}/\mathcal S_{i,i+1}$, which is regular and nonzero near the origin and equals $1$ at $u=0$.
Thus $F_A^X$ vanishes whenever any $u_i=0$, so every term in its Taylor expansion contains $\prod_i u_i$.
The quotient is jointly analytic in $(u,d)$ and polynomial in $d$.
We define
\begin{equation*}
 P_A^X(d)=\left.\frac{F_A^X(u,d)}{\prod_{i=1}^M u_i}\right|_{u=0}.
\end{equation*}
It is symmetric in the pairs $(\lambda_i,d_i)$, rational in the $\mathrm e^{\mathrm i\lambda_i}$, and regular under the stated conditions, with $P_\varnothing^X=\mel{0}{X}{0}$.

For Eq.~\eqref{eq:locality}, differentiate Eq.~\eqref{eq:residue} with respect to $b_M$ before substituting Eq.~\eqref{eq:lift} for $b_M$.
On the right, only the factor $1-a_M b_M$ depends on $b_M$.
In $F_A^X$, $d_M$ enters only through $b_M$.
Since $u_M^{-1}\partial_{d_M}b_M=-\prod_{j<M}\mathcal S(\lambda_M+u_M-\lambda_j)\to-a_M^{-1}$ as $u_M\to0$, the chain rule gives
\begin{equation*}
 \begin{aligned}
  \left.\frac{1}{u_M}\partial_{d_M}F_A^X\right|_{u_M=0}
  &=-a_M^{-1}\partial_{b_M}\bigl[(1-a_M b_M)F_{A\setminus\{M\}}^X\bigr]\\
  &=F_{A\setminus\{M\}}^X .
 \end{aligned}
\end{equation*}
Dividing by $\prod_{j<M}u_j$, letting the remaining $u_j\to0$, and using symmetry gives Eq.~\eqref{eq:locality}.

For Eq.~\eqref{eq:f-phys}, we impose the Bethe equations only on $\ket{\boldsymbol\lambda}$ and keep $\boldsymbol\lambda'$ free.
Since $z_i^L\prod_{j\ne i}\mathcal S_{ij}=1$ by Eq.~\eqref{eq:bae}, Eq.~\eqref{eq:lift} gives $a_i=z_i^L$.
To recover the finite-chain matrix element, we choose $d_i$ so that $b_i=\tilde z_i^{-L}$; multiplying by $z_i^L\prod_{j\ne i}\mathcal S_{ij}=1$ gives
\begin{equation*}
 \begin{aligned}
  1-d_i u_i
  &=\biggl(\frac{z_i}{\tilde z_i}\biggr)^L\prod_{j\ne i}\frac{\mathcal S_{ij}}{\mathcal S(\lambda_i+u_i-\lambda_j)}\\
  &=1-\biggl(L\epsilon'_0(\lambda_i)+\sum_{j\ne i}\phi_{ij}\biggr)u_i+O(u_i^2),
 \end{aligned}
\end{equation*}
using $z_i/\tilde z_i=1-\epsilon'_0(\lambda_i)u_i+O(u_i^2)$ and $\mathcal S_{ij}/\mathcal S(\lambda_i+u_i-\lambda_j)=1-\phi_{ij}u_i+O(u_i^2)$; by Eq.~\eqref{eq:gaudin}, this gives $d_i=G_{ii}+O(u_i)$.
For these $d_i$, $F_A^X/\prod_i u_i=\bigl(\prod_i[(1-z_i/\tilde z_i)/u_i]\bigr)\mathcal M_A^X$.
As $u\to0$, joint analyticity gives $P_A^X$ at $d_i=G_{ii}$ on the left.
On the right, $(1-z_i/\tilde z_i)/u_i\to\epsilon'_0(\lambda_i)$ and $\mathcal M_A^X$ tends to the diagonal matrix element, proving Eq.~\eqref{eq:f-phys}.

For Eq.~\eqref{eq:closed-d}, we impose the Bethe equations on both states at the same $L$, giving $a_i=\prod_{j\ne i}\mathcal S_{ij}^{-1}$ and $b_i=\prod_{j\ne i}\widetilde{\mathcal S}_{ij}$ (cf.\ Ref.~\cite[Eqs.~(4.1) and~(4.10)]{BorsiPozsgayPristyak2020}).
Replacing $X_I$ by $U X_I U^{-1}$ multiplies its matrix element by the ratio $\zeta=(\prod_j\tilde z_j^{-1})/(\prod_j z_j^{-1})=\prod_j(z_j/\tilde z_j)$ of the left and right eigenvalues of $U$.
Taking the matrix element of $\bd X=0$ as in Eq.~\eqref{eq:block}, with $\partial_0$ given by Eq.~\eqref{eq:derivative}, yields
\begin{equation}\label{eq:ff-offdiag}
 \biggl[(1-\zeta)\,\bd t_0+\sum_{\alpha=1}^s\delta E_\alpha\,\bd t_\alpha\biggr]
 \wedge\mathcal M_A^X(a,b)=0 ,
\end{equation}
where $\delta E_\alpha=\sum_j[\epsilon_\alpha(\lambda'_j)-\epsilon_\alpha(\lambda_j)]$.

To take a directional limit, we first extend Eq.~\eqref{eq:ff-offdiag} to independent rapidities.
For generic real momenta $p_j$, choose $I_j$ nearest to $Lp_j/(2\pi)$.
Near these momenta the map $p(\lambda_j)\mapsto[2\pi I_j+\mathrm i\sum_{k\ne j}\log\mathcal S(\lambda_j-\lambda_k)]/L$ has derivative $O(L^{-1})$ and takes values within $O(L^{-1})$ of $p_j$.
For large $L$ it is a contraction, and the roots are regular since $G_{jk}=L\epsilon'_0(\lambda_j)\delta_{jk}+O(1)$.
Thus two independent sets of generic real momenta can be approximated at the same $L$.
Since Eq.~\eqref{eq:ff-offdiag} is independent of $L$ and rational in $(z,\tilde z)$, it holds identically.

We can now set $u_i=h c_i$ with all $c_i\ne0$.
Matching $b_i=\prod_{j\ne i}\widetilde{\mathcal S}_{ij}$ to Eq.~\eqref{eq:lift} gives
\begin{equation*}
 \begin{aligned}
  1-d_i u_i&=\prod_{j\ne i}\frac{\mathcal S(\lambda_i+u_i-\lambda_j-u_j)}{\mathcal S(\lambda_i+u_i-\lambda_j)}\\
  &=1-h\sum_{j\ne i}\phi_{ij}c_j+O(h^2),
 \end{aligned}
\end{equation*}
since the argument in the numerator differs from that in the denominator by $-u_j=-h c_j$.
Thus $d_i\to c_i^{-1}\sum_{j\ne i}\phi_{ij}c_j$ as $h\to0$, precisely the choice giving $\mathcal G c=0$.
The one-form in brackets in Eq.~\eqref{eq:ff-offdiag} is $h\sum_{i\in A}c_i\mathcal E'(\lambda_i)+O(h^2)$, since $1-\zeta=h\sum_i c_i\epsilon'_0(\lambda_i)+O(h^2)$.
Multiplying Eq.~\eqref{eq:ff-offdiag} by $\prod_i[(1-z_i/\tilde z_i)/u_i]$ replaces $\mathcal M_A^X(a,b)$ by $F_A^X/\prod_i u_i$.
Dividing by $h$ and taking $h\to0$ gives Eq.~\eqref{eq:closed-d}.
\end{proof}

\section{Proofs of \texorpdfstring{Corollaries~\ref{cor:currents} and~\ref{cor:anisotropy}}{Corollaries 6 and 7}}\label{sm:corollaries}

To apply Theorem~\ref{thm:means} at $p=1,2$, we first verify the linear independence of $\epsilon'_0,\epsilon'_1,\epsilon'_2$ for a family of charges containing $Q_1$ and $Q_2$ of Proposition~\ref{prop:xxz}.
For these charges,
\begin{equation*}
 \epsilon_\mu=(2\mathrm i\sinh\eta)^\mu\partial_\lambda^\mu\epsilon_0
 \qquad(\mu=0,1,2),
\end{equation*}
where $\epsilon'_0=\mathrm i\sinh\eta/[\sin(\lambda-\mathrm i\eta/2)\sin(\lambda+\mathrm i\eta/2)]$.
The poles of $\epsilon'_0,\epsilon'_1,\epsilon'_2$ at $\lambda=\mathrm i\eta/2$ have orders one, two, and three, so these functions are linearly independent and Theorem~\ref{thm:means} applies for $p=1,2$.
The same argument shows that $\epsilon'_0,\ldots,\epsilon'_s$ are linearly independent for the hierarchy with $\epsilon_\mu\propto\partial_\lambda^\mu\epsilon_0$~\cite{Tetelman1982,GrabowskiMathieu1995,NienhuisHuijgen2021}.

For Corollary~\ref{cor:currents}, $C_0^{\calJ_r}=0$ by our normalization, and Eq.~\eqref{eq:pform-means} at $M=1$ gives $\ev{\calJ_{r0}}=v_{01}C_1^{\calJ_r}=C_1^{\calJ_r}/L$.
Since $\ev{q_r}=\epsilon_r/L$, we obtain $C_1^{\calJ_r}(\lambda_1)=\epsilon_r(\lambda_1)$ at infinitely many $\lambda_1$ (with $p(\lambda_1)=2\pi I_1/L$ as $L$ and $I_1$ vary), and hence identically by rationality in $\mathrm e^{\mathrm i\lambda_1}$; substituting into Eq.~\eqref{eq:pform-means} yields Eq.~\eqref{eq:jroots}.

For Corollary~\ref{cor:anisotropy}, $C_0^K=0$ by our normalization, and since $C_2^K$ is antisymmetric, the $\bd t_\mu\wedge\bd t_\nu$ component of Eq.~\eqref{eq:pform-means} reads
\begin{equation}\label{eq:k-comp}
 \begin{aligned}
  \ev{K_{\mu\nu}}
  &=\sum_{j=1}^M\bigl[v_{\mu j}(C_1^K)_\nu(\lambda_j)
   -v_{\nu j}(C_1^K)_\mu(\lambda_j)\bigr]\\
  &\quad+\sum_{j,k=1}^M C_2^K(\lambda_j,\lambda_k)\,v_{\mu j}v_{\nu k},
 \end{aligned}
\end{equation}
where $C_1^K(\lambda)=\sum_{\mu=0}^s(C_1^K)_\mu(\lambda)\,\bd t_\mu$ and $C_2^K(\lambda_j,\lambda_j)=0$.
It therefore suffices to show that we may choose $(C_1^K)_\mu=\partial_\Delta\epsilon_\mu$ and $C_2^K(\lambda_1,\lambda_2)=B_{12}$.

To determine these kernels from $\ev{K_{0\alpha}}$ at $M=1$ and $M=2$, we first evaluate $\ev{K_{0\alpha}}$ for arbitrary $M$.
Differentiating Eq.~\eqref{eq:bae} with respect to $\Delta$ at fixed $I_j$ gives
\begin{equation}\label{eq:k0a-proof}
 G\,\dv{\boldsymbol\lambda}{\Delta}=-L\,\partial_\Delta\boldsymbol\epsilon_0-B\mathbf 1,
\end{equation}
where $\boldsymbol\lambda=(\lambda_1,\ldots,\lambda_M)^{\mathsf T}$, $\mathbf 1=(1,\ldots,1)^{\mathsf T}$, and $\partial_\Delta\boldsymbol\epsilon_\mu=(\partial_\Delta\epsilon_\mu(\lambda_1),\ldots,\partial_\Delta\epsilon_\mu(\lambda_M))^{\mathsf T}$ with $\partial_\Delta$ taken at fixed rapidities (as in Corollary~\ref{cor:anisotropy}).
By the Feynman--Hellmann theorem, $L\ev{K_{0\alpha}}=\dv*{E_\alpha}{\Delta}$ with $E_\alpha=\sum_{j=1}^M\epsilon_\alpha(\lambda_j)$, which gives
\begin{equation}\label{eq:Kform}
 \begin{aligned}
  \ev{K_{0\alpha}}
  &=\frac{1}{L}\sum_{j=1}^M\biggl[\partial_\Delta\epsilon_\alpha(\lambda_j)+\epsilon'_\alpha(\lambda_j)\dv{\lambda_j}{\Delta}\biggr]\\
  &=\frac{1}{L}\mathbf 1^{\mathsf T}\partial_\Delta\boldsymbol\epsilon_\alpha+\frac{1}{L}\boldsymbol v_\alpha^{\mathsf T}G\,\dv{\boldsymbol\lambda}{\Delta}\\
  &=\frac{1}{L}\mathbf 1^{\mathsf T}\partial_\Delta\boldsymbol\epsilon_\alpha-\boldsymbol v_\alpha^{\mathsf T}\partial_\Delta\boldsymbol\epsilon_0-\frac{1}{L}\boldsymbol v_\alpha^{\mathsf T}B\mathbf 1\\
  &=\boldsymbol v_0^{\mathsf T}\partial_\Delta\boldsymbol\epsilon_\alpha-\boldsymbol v_\alpha^{\mathsf T}\partial_\Delta\boldsymbol\epsilon_0+\boldsymbol v_0^{\mathsf T}B\boldsymbol v_\alpha .
 \end{aligned}
\end{equation}
Here $\boldsymbol v_\mu=(v_{\mu1},\ldots,v_{\mu M})^{\mathsf T}$.
The second equality uses $\sum_{k=1}^M v_{\alpha k}G_{kj}=\epsilon'_\alpha(\lambda_j)$ from Eq.~\eqref{eq:GVw} and $G^{\mathsf T}=G$, the third uses Eq.~\eqref{eq:k0a-proof}, and the last uses $\boldsymbol v_0=\mathbf 1/L$ (from the row sums of $G$) and $B^{\mathsf T}=-B$ (from $\mathcal S(-\lambda)=\mathcal S(\lambda)^{-1}$).

At $M=1$, the terms containing $C_2^K$ and $B$ vanish.
Comparing Eqs.~\eqref{eq:k-comp} and~\eqref{eq:Kform} for $\ev{K_{0\alpha}}$ then gives
\begin{equation*}
 \begin{aligned}
  &v_{01}\bigl[(C_1^K)_\mu(\lambda_1)-\partial_\Delta\epsilon_\mu(\lambda_1)\bigr]\\
  &\qquad=v_{\mu1}\bigl[(C_1^K)_0(\lambda_1)-\partial_\Delta\epsilon_0(\lambda_1)\bigr]
 \end{aligned}
\end{equation*}
for all $\mu=0,\ldots,s$, as the $\mu=0$ case holds identically.
Multiplying by $\bd t_\mu$ and summing over $\mu=0,\ldots,s$ yields $v_{01}\bigl[C_1^K(\lambda_1)-\partial_\Delta\mathcal E(\lambda_1)\bigr]=\bigl[(C_1^K)_0(\lambda_1)-\partial_\Delta\epsilon_0(\lambda_1)\bigr]V_1$, where $\partial_\Delta\mathcal E(\lambda)=\sum_{\mu=0}^s\partial_\Delta\epsilon_\mu(\lambda)\,\bd t_\mu$.
Since $v_{01}=1/L\ne0$ and $\mathcal E'(\lambda_1)=G_{11}V_1$ ($G_{11}\ne0$) by Eq.~\eqref{eq:wV}, $C_1^K(\lambda_1)-\partial_\Delta\mathcal E(\lambda_1)$ is a scalar multiple of $\mathcal E'(\lambda_1)$, and taking the exterior product with $\mathcal E'(\lambda_1)$ yields $\mathcal E'(\lambda_1)\wedge C_1^K(\lambda_1)=\mathcal E'(\lambda_1)\wedge\partial_\Delta\mathcal E(\lambda_1)$.
Because both sides are rational in $\mathrm e^{\mathrm i\lambda_1}$ (by Theorem~\ref{thm:means} and Eq.~\eqref{eq:scat}, as in Sec.~\ref{sm:bethe}) and agree at infinitely many $\lambda_1$ (with $p(\lambda_1)=2\pi I_1/L$ as $L$ and $I_1$ vary), this equality holds identically.
We can therefore choose $C_1^K(\lambda)=\partial_\Delta\mathcal E(\lambda)$, i.e., $(C_1^K)_\mu=\partial_\Delta\epsilon_\mu$ (Sec.~\ref{sm:bethe}).

At $M=2$, with this choice of $C_1^K$, the one-magnon terms cancel between Eqs.~\eqref{eq:k-comp} and~\eqref{eq:Kform}.
Using $v_{01}=v_{02}=1/L$ and the antisymmetry of $C_2^K$ and $B$, the difference of the two equations reduces to
\begin{equation*}
 \frac{1}{L}\bigl[C_2^K(\lambda_1,\lambda_2)-B_{12}\bigr](v_{\alpha2}-v_{\alpha1})=0
 \qquad(\alpha=1,\ldots,s).
\end{equation*}
For generic $(\lambda_1,\lambda_2)$, the linear independence of $\epsilon'_0,\epsilon'_1$ implies that $\mathcal E'(\lambda_1)$ and $\mathcal E'(\lambda_2)$ are linearly independent, so Eq.~\eqref{eq:wV} gives $V_2\ne V_1$; since $v_{01}=v_{02}=1/L$, we have $v_{\alpha2}\ne v_{\alpha1}$ for some $\alpha\ge1$ and hence $C_2^K(\lambda_1,\lambda_2)=B_{12}$.
Because both $C_2^K(\lambda_1,\lambda_2)$ and $B_{12}$ are rational in $\mathrm e^{\mathrm i\lambda_1},\mathrm e^{\mathrm i\lambda_2}$ (by Theorem~\ref{thm:means} and Eq.~\eqref{eq:scat}) and any generic pair $(\lambda_1,\lambda_2)$ with real momenta can be approximated arbitrarily closely by regular two-magnon Bethe roots as $L,I_1,I_2$ vary (proof of Lemma~\ref{lem:lhs}), this equality holds identically.
Substituting $(C_1^K)_\mu=\partial_\Delta\epsilon_\mu$ and $C_2^K(\lambda_1,\lambda_2)=B_{12}$ into Eq.~\eqref{eq:k-comp} yields Eq.~\eqref{eq:kroots} for arbitrary $M$.

\section{Equivalence to the conjectured next-nearest-neighbor formulas}\label{sm:pozsgay}

We identify the derivatives $\omega_{ab}$ and $W_{ab}$ of Ref.~\cite{Pozsgay2017Excited} with the mean values of the charge densities, currents, and two-form $K$ for all $a,b\ge0$, and recover the conjectured next-nearest-neighbor formulas from Eqs.~\eqref{eq:ev-z1z3} and~\eqref{eq:ev-x1x3}.
To match the normalization of Ref.~\cite{Pozsgay2017Excited}, we first factor $c_\mu=(-2\sinh\eta)^\mu$ out of $\epsilon_\mu=(2\mathrm i\sinh\eta)^\mu\partial_\lambda^\mu\epsilon_0$ (Sec.~\ref{sm:corollaries}) by setting $\hat\epsilon_n(\lambda)=(-\mathrm i\partial_\lambda)^n\epsilon_0(\lambda)$ ($n\ge0$), so that $\epsilon_\mu=c_\mu\hat\epsilon_\mu$.
In the notation of Ref.~\cite[Eqs.~(2.38) and~(2.43)]{Pozsgay2017Excited},
\begin{equation*}
 q_n=-\hat\epsilon_{n+1}=\mathrm i\hat\epsilon'_n,\qquad
 \left.\partial_x^n\tilde q_+(\lambda,\mathrm i x)\right|_{x=\eta/2}
 =\partial_\eta\hat\epsilon_n+\tfrac{\mathrm i}{2}\hat\epsilon'_n .
\end{equation*}
As in Corollaries~\ref{cor:currents} and~\ref{cor:anisotropy}, we denote by $\hat{\boldsymbol\epsilon}_n$, $\hat{\boldsymbol\epsilon}'_n$, and $\partial_\eta\hat{\boldsymbol\epsilon}_n$ the column vectors with entries $\hat\epsilon_n(\lambda_j)$, $\hat\epsilon'_n(\lambda_j)$, and $\partial_\eta\hat\epsilon_n(\lambda_j)$, and set $\hat{\boldsymbol v}_n=G^{-1}\hat{\boldsymbol\epsilon}'_n$.
The Gaudin matrix in Ref.~\cite{Pozsgay2017Excited} is $-\mathrm i G$, so applying its inverse $\mathrm i G^{-1}$ to the column vector $\mathrm i\hat{\boldsymbol\epsilon}'_n$ of $q_n$ gives $-\hat{\boldsymbol v}_n$.
Writing $\hat\jmath_{ab}$ and $\hat k_{ab}$ for the right-hand sides of Eqs.~\eqref{eq:jroots} and~\eqref{eq:kroots} with $\hat\epsilon_n$ and $\partial_\eta$ in place of $\epsilon_\mu$ and $\partial_\Delta$ (where $\tilde G=\sinh\eta\,B$ replaces $B$), we find from Ref.~\cite[Eqs.~(2.37) and~(2.41)]{Pozsgay2017Excited} that the state-dependent parts $\Psi_{ab}$ and $P_{ab}$ of $\omega_{ab}$ and $W_{ab}$ satisfy, for all $a,b\ge0$,
\begin{equation}\label{eq:sm-psi-p}
 \begin{aligned}
  \Psi_{ab}&=2\hat{\boldsymbol v}_b^{\mathsf T}\hat{\boldsymbol\epsilon}_{a+1}=2\hat\jmath_{a+1,b},\\
  P_{ab}&=-2(\hat{\boldsymbol v}_a^{\mathsf T}\partial_\eta\hat{\boldsymbol\epsilon}_b-\hat{\boldsymbol v}_b^{\mathsf T}\partial_\eta\hat{\boldsymbol\epsilon}_a+\hat{\boldsymbol v}_a^{\mathsf T}\tilde G\hat{\boldsymbol v}_b)=-2\hat k_{ab}.
 \end{aligned}
\end{equation}
Since $G^{\mathsf T}=G$, we have $\hat{\boldsymbol v}_a^{\mathsf T}\hat{\boldsymbol\epsilon}'_b=(\hat{\boldsymbol\epsilon}'_a)^{\mathsf T}G^{-1}\hat{\boldsymbol\epsilon}'_b=\hat{\boldsymbol v}_b^{\mathsf T}\hat{\boldsymbol\epsilon}'_a$.
Thus the two terms proportional to $\tfrac{\mathrm i}{2}$ cancel on substituting $\partial_\eta\hat{\boldsymbol\epsilon}_n+\tfrac{\mathrm i}{2}\hat{\boldsymbol\epsilon}'_n$ into Ref.~\cite[Eq.~(2.41)]{Pozsgay2017Excited}.
The same identity, together with $\hat{\boldsymbol\epsilon}_{n+1}=-\mathrm i\hat{\boldsymbol\epsilon}'_n$ and $\tilde G^{\mathsf T}=-\tilde G$, gives $\Psi_{ab}=\Psi_{ba}$ and $P_{ab}=-P_{ba}$.
The first line of Eq.~\eqref{eq:sm-psi-p} recovers the identification of $\Psi_{ab}$ with the mean values of the charge densities and generalized currents (cf.\ Refs.~\cite{BorsiPozsgayPristyak2020,FukaiKleinemuehlPozsgayVernier2024}).
The derivatives in Ref.~\cite[Eq.~(2.24)]{Pozsgay2017Excited} are
\begin{align*}
 \omega_{ab}&=-\Psi_{ab}-\tfrac12(-1)^b\partial_\lambda^{a+b}\kappa(\mathrm i\lambda)|_{\lambda=0},\\
 W_{ab}&=-P_{ab}+\tfrac12(-1)^b\partial_\lambda^{a+b}\tilde\kappa(\mathrm i\lambda)|_{\lambda=0},
\end{align*}
with $\kappa(\mathrm i\lambda)=\coth(\lambda-\eta)-\coth(\lambda+\eta)$ and $\tilde\kappa(\mathrm i\lambda)=\coth(\lambda-\eta)+\coth(\lambda+\eta)$; since $\kappa(\mathrm i\lambda)$ is even and $\tilde\kappa(\mathrm i\lambda)$ is odd, $\omega_{ab}=\omega_{ba}$ and $W_{ab}=-W_{ba}$.

Restoring $c_\mu$ ($\epsilon_\mu=c_\mu\hat\epsilon_\mu$, $\boldsymbol v_\mu=c_\mu\hat{\boldsymbol v}_\mu$) and using $\sinh\eta\,\partial_\Delta=\partial_\eta$, we obtain from Corollaries~\ref{cor:currents} and~\ref{cor:anisotropy}
\begin{equation}\label{eq:sm-rescale}
 \begin{aligned}
  \ev{\calJ_{\alpha\mu}}&=c_\alpha c_\mu\hat\jmath_{\alpha\mu},\\
  \sinh\eta\,\ev{K_{\mu\nu}}&=c_\mu c_\nu\hat k_{\mu\nu}+c_\mu(\partial_\eta c_\nu)\hat\jmath_{\nu\mu}
  \\&\qquad
  -c_\nu(\partial_\eta c_\mu)\hat\jmath_{\mu\nu}.
 \end{aligned}
\end{equation}
In $\ket{0}$ ($\Psi_{ab}=P_{ab}=0$), the derivatives take the values $\omega_{00}=\coth\eta$, $W_{10}=-1/\sinh^2\eta$,
\begin{equation*}
 \omega_{20}=-\omega_{11}=\frac{2\Delta}{\sinh^3\eta},\qquad
 W_{21}=\frac{2(1+2\Delta^2)}{\sinh^4\eta}.
\end{equation*}
Combining Eqs.~\eqref{eq:sm-psi-p} and~\eqref{eq:sm-rescale} with these values gives
\begin{align}
 \ev{\calJ_{10}}&=\sinh\eta\,\omega_{00}-\Delta,\notag\\
 \ev{\calJ_{12}}&=4\sinh^3\eta\,\omega_{20}-8\Delta,\notag\\
 \ev{\calJ_{21}}&=4\sinh^3\eta\,\omega_{11}+8\Delta,\label{eq:sm-j-dict}\\
 \ev{K_{01}}&=\coth\eta\,\omega_{00}+W_{10}-1,\notag\\
 \ev{K_{12}}&=4\sinh^2\eta\,W_{21}-4\Delta\sinh\eta\,(\omega_{20}-2\omega_{11})+8.\label{eq:sm-k-dict}
\end{align}

Inserting Eqs.~\eqref{eq:sm-j-dict} and~\eqref{eq:sm-k-dict} into Eqs.~\eqref{eq:ev-z1z3} and~\eqref{eq:ev-x1x3} cancels all constant terms and gives
\begin{align}
 \ev{\sigma^z_1\sigma^z_3}&=2\coth(2\eta)\,\omega_{00}+W_{10}\notag\\
 &\quad+\frac{\tanh\eta}{4}(\omega_{20}-2\omega_{11})-\frac{\sinh^2\eta}{4}W_{21},\label{eq:sm-poz-zz}\\
 \ev{\sigma^x_1\sigma^x_3}&=-\frac{\omega_{00}}{\sinh(2\eta)}-\frac{\cosh(2\eta)}{2}W_{10}\notag\\
 &\quad-\frac{\cosh(2\eta)\tanh\eta}{8}(\omega_{20}-2\omega_{11})\notag\\
 &\quad+\frac{\sinh^2\eta}{8}W_{21}.\label{eq:sm-poz-xx}
\end{align}
Equations~\eqref{eq:sm-poz-zz} and~\eqref{eq:sm-poz-xx} reproduce the finite-temperature formulas of Ref.~\cite[Eqs.~(69a) and~(69b)]{BoosDamerauGoehmann2008}, evaluated here on the Bethe roots as conjectured in Ref.~\cite[Conjecture~1]{Pozsgay2017Excited}.
In the notation of Refs.~\cite{BoosGoehmannKlumperSuzuki2007,TrippeGoehmannKlumper2010}, $W$ corresponds to $\omega'/\eta$~\cite[footnote~4]{Pozsgay2017Excited}.

\end{document}